\documentclass[11pt,letterpaper]{article}
\usepackage[margin=1in]{geometry}
\usepackage{amsmath,amssymb,amsthm,graphicx,tikz}
\usepackage{booktabs,tabularx,threeparttable,enumitem}
\usepackage{microtype}
\usepackage[authoryear,round]{natbib}
\usepackage[hidelinks]{hyperref}
\hypersetup{pdftitle={What If Everyone Fully Complies Throughout: Multisite IV for Identifying the Cumulative ATE},pdfauthor={Fan Yang, Zhengyan Xu, Xu Qin, Guanglei Hong}}
\newtheorem{theorem}{Theorem}
\newtheorem{assumption}{Assumption}
\newcommand{\independent}{\perp\!\!\!\perp}

\begin{document}
\begin{center}
{\LARGE\bfseries What If Everyone Fully Complies Throughout:\\[4pt]
Multisite IV for Identifying the Cumulative ATE\par}
\vspace{1em}
{\large Fan Yang$^{1,2}$\quad Zhengyan Xu$^3$\quad Xu Qin$^4$\quad Guanglei Hong$^5$\par}
\vspace{0.6em}
\small
$^1$Yau Mathematical Sciences Center, Tsinghua University, Beijing, China\\$^2$Beijing Institute of Mathematical Sciences and Applications, Beijing, China\\$^3$Department of Economics, University of Pennsylvania, Philadelphia, PA, USA\\$^4$Department of Health and Human Development, University of Pittsburgh, Pittsburgh, PA, USA\\$^5$Department of Comparative Human Development, University of Chicago, IL, USA
\end{center}
\begin{abstract}
Multi-phase interventions aim to foster durable improvements in outcomes. An estimand of key scientific interest is the cumulative average treatment effect (ATE), which quantifies the combined impact of a multi-phase treatment sequence relative to a control sequence. However, among individuals who do not respond well to the treatment in an earlier phase, some may subsequently display noncompliant behaviors. At the same time, exposure to the earlier-phase treatment is expected to both directly and indirectly influence an individual's potential outcomes. Posttreatment noncompliance complicates evaluations of the cumulative ATE especially as the number of phases increases. Our research builds on an instrumental variable (IV) strategy for multisite trials. The Phase 1 random treatment assignments within each site allow identification of the intention-to-treat (ITT) effects on later treatments and outcomes. Utilizing within-site randomization and cross-site variation, the design enables robust estimation of the cumulative ATE in the presence of noncompliance, unmeasured pretreatment confounding, and measured posttreatment confounding. Our strategy relaxes both the conventional exclusion restriction and sequential ignorability assumptions. We derive the identification assumptions, assess the performance of the new strategy through simulation studies, and clarify data requirements for estimation. According to the simulation results, our proposed MSMT-IV estimator excels in bias reduction. It outperforms in estimation accuracy when the number of sites is sufficiently large. We reanalyze data from the Tennessee class size study, in which students and teachers were randomly assigned to either small or regular class types in kindergarten with noncompliance emerging in Grade 1 or 2.

\end{abstract}
\vfill
\noindent\begin{minipage}{\linewidth}
\footnotesize
\rule{0.25\linewidth}{0.4pt}\par\smallskip
All authors contributed equally to this study and are listed in reverse alphabetical order. Correspondence concerning this article should be addressed to Fan Yang, Yau Mathematical Sciences Center, Tsinghua University, Beijing, China 100084. E-mail: yangfan1987@tsinghua.edu.cn. We thank Robert Olsen, Youmi Suk, and Vivian Wong for their helpful comments. Xu Qin is supported by the National Science Foundation CAREER Award 2337612. Any opinions, findings, and conclusions or recommendations expressed in this material are those of the authors. The authors report no competing interests to declare.
\end{minipage}
\clearpage
\section{Introduction}

In educational and psychological research, many interventions are light touch, producing only short-lived effects. Fadeout in the impacts of child and adolescent interventions has been a major concern \citep{Bailey2017,Bailey2020,Hart2024}. Reinforcing an initial intervention through additional phases of exposure may help extend its impact, transforming temporary improvements into long-term gains. Multi-phase interventions have been developed to guide participants through sequences of treatments that build on one another to promote durable improvements in human development and well-being. For example, in the National Study of Learning Mindsets \citep{yeager2019national}, a nationally representative, multisite randomized trial, ninth graders in each of 74 schools were randomly assigned to an online growth mindset intervention or a control condition. To promote sustained impacts during the transition to high school, the intervention was delivered in two sessions, with the second extending and deepening the concepts introduced in the first. Other examples of multi-phase interventions include the Fast Track randomized trial spanning from first through tenth grade to prevent conduct problems \citep{CPPRG2019}, and the PROSPER intervention consisting of a family-focused program in Grade 6 followed by a school-based program in Grade 7 \citep{spoth2011six}.

Multi-phase intervention programs aim to foster durable improvements through sequential treatments. An estimand of key scientific interest is the cumulative average treatment effect (ATE), which quantifies the combined impact of an entire multi-phase treatment sequence relative to a control sequence in the target population. Since the treatments delivered in later phases may amplify, sustain, or in some cases attenuate the effects of earlier ones, if the analyst simply evaluates treatment effects separately for each phase, the sum of single-phase treatment effects may misrepresent the program’s overall effectiveness. 

However, evaluations of the cumulative ATE may be complicated by noncompliance following the initial phase\footnote{This study is focused on noncompliance due to selection. It is different from Sequential Multiple Assignment Randomized Trials (SMART) that are designed to evaluate different sets of reassignment rules based on intermediate responses.}, which becomes more likely as the number of treatment phases increases. In many clinical trials, patients may stop following the protocol midway through a study due to side effects, perceived lack of benefit, or logistical challenges. This prevalent phenomenon is also known as ``nonadherence" or ``partial exposure." Such noncompliance would likely lead to bias when a study was originally designed to evaluate the treatment effect under full compliance. We will show in the next section that existing strategies for handling noncompliance following partial exposure are often inadequate as they typically fail to identify the cumulative ATE.

A notable example is the Student Teacher Achievement Ratio (Project STAR) study in the 1980s \citep{finn1990answers, mosteller1995tennessee}, a statewide multisite randomized trial designed to evaluate the cumulative effect of class size reduction on student achievement from kindergarten to third grade. Within each of 79 Tennessee schools that participated in the study, students were randomly assigned to either small classes (13–17 students) or regular classes (22–25 students) when they entered kindergarten. Although by design students were expected to experience the same class size throughout the multi-year study, they might be moved from one class type to another between the years. 

The presence of noncompliance poses challenges for the identification of the cumulative ATE, as compliers to the initial assignment may differ systematically from noncompliers in measured and unmeasured pretreatment characteristics. In addition, posttreatment confounding can arise when treatment decisions in the later phases are influenced by students' intermediate outcomes of the previous phases. For example, in Project STAR, a student's kindergarten (Phase 1) performance may affect both the type of class the student attends and the student's performance in Grade 1 (Phase 2). As a result, it becomes a post-Phase 1 confounder of the relationship between the treatment and the outcome in Phase 2. Regression-based adjustments for posttreatment confounders are expected to bias the treatment effect estimation \citep{Rosenbaum1984}. 

In our earlier research, by utilizing an instrumental variable (IV) framework for multisite randomized trials \citep{ReardonRaudenbush2013}, we addressed these challenges with a focus on two-phase interventions \citep{hong2026twophase}. The Phase 1 random assignments of individuals within each site to an intervention or control group allow identification of the intention-to-treat (ITT) effects on later treatments and outcomes. Utilizing within-site randomization and cross-site variation, the design enables robust estimation of the cumulative ATE in the presence of noncompliance, unmeasured pretreatment confounding, and measured posttreatment confounding.

This study introduces a unified, scalable causal inference framework for multi-phase interventions, enabling more credible evaluations of programs designed to produce sustained impacts over time. Building on our earlier work on two-phase treatment sequences, we extend the proposed multisite instrumental variable framework to settings with more than two treatment phases, allowing identification and estimation of the cumulative ATE while overcoming limitations of existing methods that analysts are most familiar with. This extension is nontrivial, as noncompliance typically becomes more prevalent and complex as the number of phases increases, intensifying posttreatment confounding and increasing the risk of violating the assumptions underlying existing methods. Our strategy leverages the structure of multisite randomized trials to accommodate posttreatment confounding and reduce reliance on clearly implausible assumptions.

\section{Limitations of Existing Methods for Evaluating Multi-Phase Interventions}

Despite the complexity of evaluating cumulative ATE of multi-phase interventions, many application studies often rely on conventional methods for assessing single-phase interventions, such as analysis of variance (ANOVA) and analysis of covariance (ANCOVA), or those for analyzing longitudinal data, such as mixed-effects models. Although these approaches are intuitive and widely applied, they are generally inadequate for estimating cumulative average treatment effects (ATEs) in the presence of noncompliance, unmeasured
pretreatment confounding, and posttreatment confounding. Below, we review several commonly adopted strategies and discuss their limitations in this setting.

\textit{ANOVA.} A common practice for evaluating the ATE is to compare the final outcome between individuals randomized to the initial treatment condition and those randomized to the control condition, using a simple ANOVA or regression of the outcome on the initial treatment indicator, which is known as intention-to-treat (ITT) analyses \citep[e.g.,][]{marcus2013randomized}. This approach implicitly treats the initial randomization as the sole determinant of treatment exposure, ignoring deviations from the assigned condition across later phases. In multi-phase interventions, however, noncompliance is often nontrivial. Some of the individuals initially assigned to the control group may have partial exposure to the treatment, while some of the individuals initially assigned to the treatment group may have partial exposure to the control condition. As a result, a comparison of the mean outcome between the two groups according to their initial treatment assignment would likely underestimate the cumulative ATE. While ITT analyses remain valuable for policy evaluation, they do not recover the cumulative causal effect of sustained treatment exposure in the presence of noncompliance \citep[e.g.,][]{gupta2011intention}.

\textit{ANOVA Excluding Visible Noncompliers.} To account for treatment sequencing, some studies compare individuals who received the treatment over all phases with those who never received the treatment, discarding participants who exhibited any form of noncompliance \citep[e.g.,][]{packer2019effect}. This method ignores the complexities introduced by deviations from the initially assigned treatment. In principle, this approach can yield unbiased estimates under two stringent conditions: (a) the treatment effect is identical for compliers and noncompliers, and (b) noncompliance is completely random, such that the two treatment arms remain comparable after excluding noncompliant participants. In practice, however, these conditions are rarely met. Compliance is typically driven by motivation, symptom severity, or contextual resources, factors that often also moderate treatment effects. Furthermore, compliance patterns frequently differ between the treatment arms. Consequently, this approach may introduce selection bias and generate estimates that do not accurately reflect the cumulative causal effect of sustained treatment exposure.

\textit{ANCOVA Excluding Visible Noncompliers.} To reduce selection bias, some researchers extend the second approach by further adjusting for baseline characteristics using ANCOVA. Although covariate adjustment can reduce bias associated with measured baseline differences, it does not account for unmeasured confounding. The method remains problematic when the treatment effect varies as a function of baseline confounders. This limitation can be mitigated by including interactions between the treatment indicator and baseline confounders in the model. 
Nevertheless, the conclusions may rely heavily on extrapolation. For example, in Project STAR, if all the lowest-achieving students move from a regular class to a small class, there will be a lack of empirical information for the lowest-achieving students' outcome of attending a regular class throughout.  

\textit{ANCOVA Including Visible Noncompliers.} Another common strategy retains noncompliers when modeling the main effects of phase-specific treatments, along with treatment interactions, within an ANCOVA framework. This approach assumes that differences between treatment sequence groups can be fully explained by observed pretreatment covariates \citep[e.g.,][]{xi2018comparison}. In multi-phase interventions, however, noncompliant behaviors are often influenced by unmeasured baseline characteristics and posttreatment covariates, which cannot be appropriately adjusted for by standard ANCOVA. Thus, the estimation of the cumulative ATE will remain biased.

\textit{Two-way Fixed Effects Models.} Two-way fixed effects models are often used to analyze multi-phase intervention data. These models regress the time-varying outcome on the cumulative number of treatment phases an individual has been exposed to by each time point, with adjustment for individual and time fixed effects. The individual fixed effects account for all measured and unmeasured time-invariant individual characteristics, and the time fixed effects account for common temporal factors affecting all individuals. If the treatment effect is assumed to be constant over time and independent of an individual's prior treatment history, the cumulative ATE equals the average treatment effect per phase multiplied by the number of phases. Alternative model specifications can allow the cumulative treatment effect to follow a nonlinear process \citep[e.g.,][]{hollingsworth2025thousand}. Violations of the assumption of constant treatment effects can lead to bias \citep[e.g.,][]{deChaisemartin2020}. Although this assumption can be relaxed by incorporating interactions between treatment and observed baseline individual characteristics, the method cannot account for interactions involving unobserved baseline covariates. Estimates of cumulative treatment effects may also be biased when treatment assignments or treatment effects depend on time-varying factors that are affected by earlier treatment phases \citep[]{goodman2021difference,callaway2021difference}. 

\textit{Growth curve model.} An alternative approach is growth curve modeling, which similarly regresses the time-varying outcome on the cumulative number of treatment phases an individual has been exposed to by each time point, possibly with adjustment for observed pretreatment covariates \citep[e.g.,][]{chou2003longitudinal}. This model replaces the individual fixed effects in the two-way fixed effects model with an individual-specific random intercept. By additionally including an individual-specific random slope for the time-varying treatment variable, it allows the treatment effect to vary randomly across individuals, thereby avoiding the overly strong assumption of a constant treatment effect imposed by the two-way fixed effects model. The cumulative ATE is obtained in the same way as in the two-way fixed effects model. However, the model cannot adjust for unmeasured baseline confounders or for posttreatment confounders.

\textit{Inverse-probability-of-treatment weighting (IPTW).} Researchers have used marginal structural models to evaluate the cumulative effects of time-varying treatments \citep{HongRaudenbush2008, RobinsHernanBrumback2000, hernan2000marginal} or per-protocol effects under treatment nonadherence \citep{HernanRobins2017PerProtocol,SmithCoffmanHudgens2021}. This weighting strategy can remove confounding associated with observed posttreatment as well as pretreatment covariates. However, it requires that, after adjusting for the observed treatment and covariate history, no unmeasured factors remain that influence both subsequent treatment (or adherence) and the outcome. This assumption is violated not only when noncompliance decisions are driven by unmeasured posttreatment factors but also when there exist unmeasured pretreatment factors that also influence the outcome, such as anticipated side effects or clinician judgment about prognosis.

\textit{Instrumental variable (IV).} Another common approach for addressing noncompliance is IV estimation \citep{Bloom1984}. This approach requires the exclusion restriction: the instrument must affect the outcome only through its impact on the treatment, with no direct effect on the outcome. In multi-phase interventions with noncompliance after the initial phase, this assumption is usually violated because the instrument can influence the outcome directly through exposure to the Phase 1 treatment, regardless of compliance in subsequent phases. Consequently, the standard IV method may fail to identify the cumulative ATE.

\section{Rationale for the MSMT-IV Strategy}
We present in detail the rationale for the MSMT-IV strategy in a three-phase intervention with posttreatment noncompliance and assess the performance of this strategy through simulations. This is the simplest setting that exhibits the features of the general case of $T \geq 3$ phases, in which interactions among the $T$ phases arise and repeated posttreatment confounding occurs. We then show the direct extension of our strategy to $T$-phase interventions with or without additional noncompliance in Phase 1. 

\subsection{Notation and Causal Estimand}
Let $D_{1ik}$ denote the Phase 1 treatment assignment for individual $i$ in site $k$, where $D_{1ik}=1$ indicates assignment to the experimental condition and $D_{1ik}=0$ indicates assignment to the control condition. In Project STAR, $D_{1ik}$ is randomized within each school $k$. Because there was full compliance in kindergarten, the assigned and received treatments coincide in Phase 1 for all students. Let $D_{2ik}$ and $D_{3ik}$ denote binary indicators of treatment receipt in Phases 2 and 3, respectively, taking the value $1$ if the individual receives the experimental treatment and $0$ otherwise. Observed baseline covariates for individual $i$ in site $k$ are collected in the vector $X_{ik}$, and unobserved baseline characteristics are represented by $U_{ik}$. We write $S_i = k$ to indicate that individual $i$ belongs to site $k$, and $\mathrm{E}(\cdot\mid S_i=k)$ for the expectation over individuals within site $k$.

We define potential intermediate outcomes and potential treatment receipts as functions of the treatment history up to that point. All potential outcomes are defined under the stable unit treatment value assumption (SUTVA), which implies that there is a standard version of each treatment and that individual outcomes are unaffected by the treatments of others within or across sites.

For \(d_1 \in \{0,1\}\), let \(Y_{1ik}(d_1)\) be the potential intermediate outcome at the end of Phase 1 and \(D_{2ik}(d_1)\) the potential treatment receipt in Phase 2, both as functions of the Phase 1 assignment. The individual-specific effect of the Phase 1 treatment on \(Y_1\) is $\delta_{1ik} = Y_{1ik}(1) - Y_{1ik}(0).
$ Averaging over individuals within site \(k\) gives the site-specific ATE, \(\delta^{\text{ATE}}_{1k} = \mathrm{E}(\delta_{1ik}\mid S_i=k)\), and averaging over the population of sites gives the population ATE, $\delta^{\text{ATE}}_1 = \mathrm{E}(\delta^{\text{ATE}}_{1k})$.

For \(d_1,d_2 \in \{0,1\}\), let \(Y_{2ik}(d_1,d_2)\) be the potential intermediate outcome at the end of Phase 2 and \(D_{3ik}(d_1,d_2)\) the potential treatment receipt in Phase 3, each as a function of the Phase 1 assignment and Phase 2 treatment. The corresponding potential outcomes as functions of Phase 1 assignment are \(Y_{2ik}(d_1)=Y_{2ik}(d_1,D_{2ik}(d_1))\) and \(D_{3ik}(d_1)=D_{3ik}(d_1,D_{2ik}(d_1))\). The individual-specific cumulative effect of receiving the first two phases of treatment on the intermediate outcome \(Y_2\) is
$
\delta_{2ik} = Y_{2ik}(1,1) - Y_{2ik}(0,0).
$
The corresponding site-specific cumulative ATE, \(\delta^{\text{ATE}}_{2k}\), and population cumulative ATE, \(\delta^{\text{ATE}}_2\), are defined analogously.

Similarly, we use \(Y_{3ik}(d_1,d_2,d_3)\), for \(d_1,d_2,d_3 \in \{0,1\}\), to denote the potential outcome at the end of Phase 3 as a function of the triplet consisting of Phase 1 assignment and treatment receipts in Phases 2 and 3, with \(Y_{3ik}(d_1)=Y_{3ik}(d_1,D_{2ik}(d_1),D_{3ik}(d_1))\) denoting the corresponding potential outcome as a function of the Phase 1 assignment. The causal estimand of primary interest is the cumulative effect of receiving the experimental treatment throughout all three phases relative to receiving the control condition throughout. For student \(i\) in school \(k\), this is the individual-specific contrast
$
\delta_{3ik} = Y_{3ik}(1,1,1) - Y_{3ik}(0,0,0),
$
which corresponds to the Project STAR research question of attending a small class rather than a regular class from kindergarten through Grade 2. Averaging over individuals within site \(k\) gives the site-specific cumulative ATE, \(\delta^{\text{ATE}}_{3k} = \mathrm{E}(\delta_{3ik}\mid S_i=k)\), and averaging over the population of sites gives the population cumulative ATE,
\[
\delta^{\text{ATE}}_3 = \mathrm{E}(\delta^{\text{ATE}}_{3k}).
\]

\subsection{Theoretical Models}
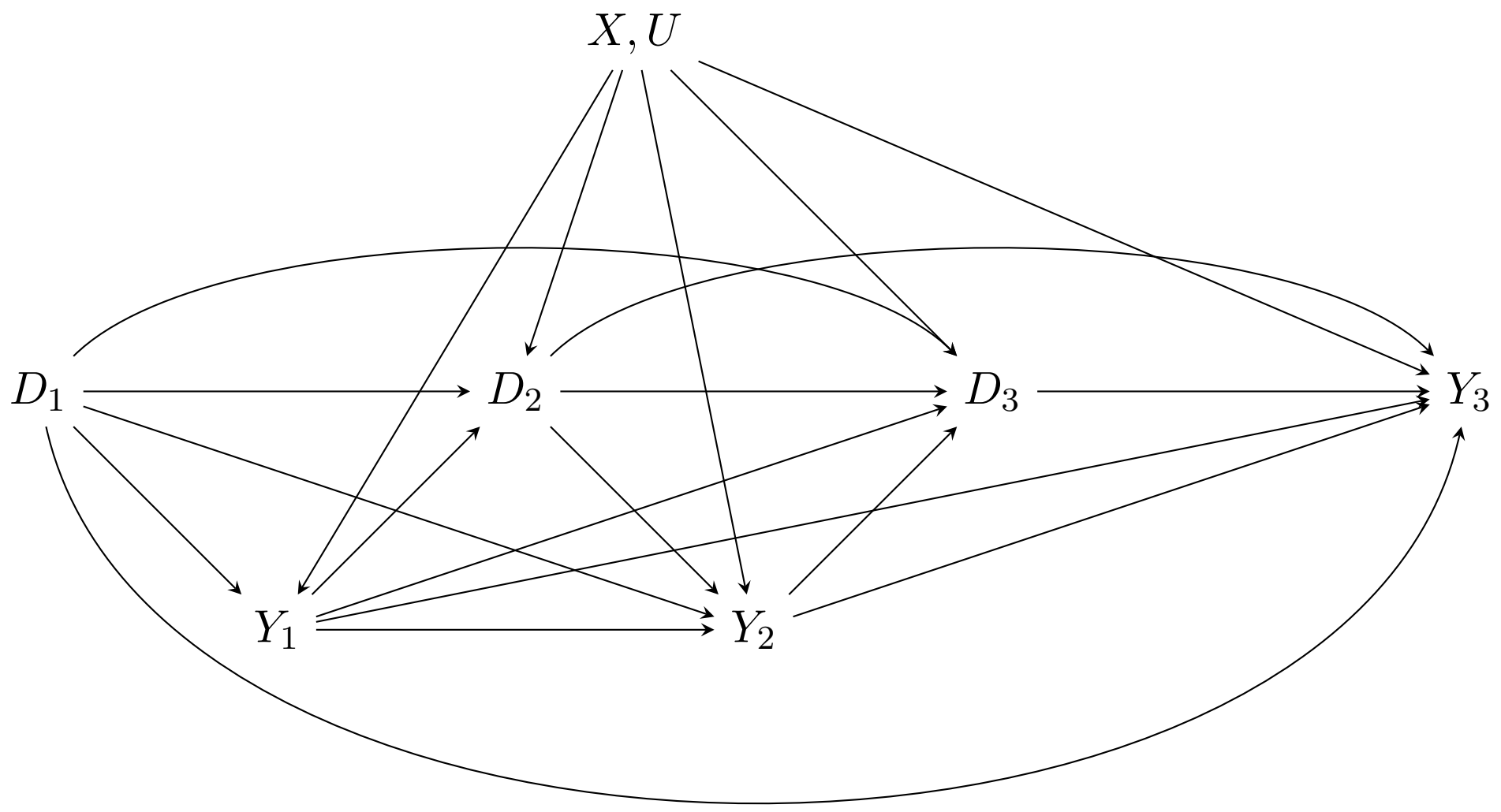
\begin{figure}[t]
\centering
\begin{tikzpicture}[>=stealth]
  \node (D1)  at (0,0) {$D_1$};
  \node (D2) at (4,0) {$D_2$};
  \node (D3) at (8,0) {$D_3$};
  \node (Y3)  at (12,0) {$Y_3$};
  \node (Y1) at (2,-2) {$Y_1$};
  \node (Y2) at (6,-2) {$Y_2$};
  \node (XU) at (5,3) {$X,U$};

  \draw[->] (D1) -- (D2);
  \draw[->] (D1) -- (Y1);
  \draw[->] (D1) -- (Y2);
  \draw[->] (D1) .. controls (1,-4.5) and (11,-4.5) .. (Y3);
  \draw[->] (D1) .. controls (1.5,1.5) and (6.5,1.5) .. (D3);

  \draw[->] (Y1) -- (Y2);
  \draw[->] (Y1) -- (D2);
  \draw[->] (Y1) -- (D3);
  \draw[->] (D2) -- (D3);
  \draw[->] (D2) -- (Y2);
  \draw[->] (Y2) -- (D3);

  \draw[->] (Y1) -- (Y3);
  \draw[->] (Y2) -- (Y3);
  \draw[->] (D3) -- (Y3);
  \draw[->] (D2) .. controls (5.5,1.5) and (10.5,1.5) .. (Y3);
  
  \draw[->] (XU) -- (D2);
  \draw[->] (XU) -- (D3);
  \draw[->] (XU) -- (Y1);
  \draw[->] (XU) -- (Y2);
  \draw[->] (XU) -- (Y3);

\end{tikzpicture}
\caption{Directed Acyclic Graph for Three-Phase Treatment Sequences with Noncompliance.}\label{fig1}
\end{figure}

Figure \ref{fig1} depicts the relationships among $X, U, D_1, Y_1, D_2, Y_2, D_3$ and $Y_3$; subscripts are suppressed in the figure. For student $i$ in school $k$, each treatment receipt and each outcome depends on the treatment sequence up to that point and on all earlier intermediate outcomes, in addition to $X_{ik}$, $U_{ik}$, and school membership, which we leave implicit. Thus the first intermediate potential outcome $Y_{1ik}(d_1)$ depends on the Phase 1 assignment $d_1$; the Phase 2 treatment receipt depends in addition on the Phase 1 outcome, $D_{2ik}(d_1) = D_{2ik}(d_1, Y_{1ik}(d_1))$; the second intermediate potential outcome depends on the treatment sequence through Phase 2 and the Phase 1 outcome, $Y_{2ik}(d_1,d_2) = Y_{2ik}(d_1, Y_{1ik}(d_1), d_2)$; the Phase 3 treatment receipt depends on the same treatment sequence and both Phase 1 and Phase 2 intermediate outcomes, $D_{3ik}(d_1,d_2) = D_{3ik}(d_1, Y_{1ik}(d_1), d_2, Y_{2ik}(d_1,d_2))$; and the final potential outcome depends on the full treatment sequence and both intermediate outcomes, $Y_{3ik}(d_1,d_2,d_3) = Y_{3ik}(d_1, Y_{1ik}(d_1), d_2, Y_{2ik}(d_1,d_2), d_3)$. The intermediate outcomes thus play a dual role: each is affected by earlier treatments and in turn affects later treatment receipt and later outcomes. 

We now specify the theoretical models, that is, the data-generation mechanisms for $Y_{2ik}(d_1, d_2)$ and $Y_{3ik}(d_1,d_2,d_3)$, where $d_1,d_2, d_3\in\{0, 1\}$, as in Equations (\ref{eq1}) and (\ref{eq2}):
\begin{align}
&Y_{2ik}(d_1, d_2) = \pi^{Y_2}_{0ik}+\pi^{Y_2}_{1ik}d_1+\pi^{Y_2}_{2ik}d_2+\pi^{Y_2}_{12ik} d_1 d_2+\theta^{Y_2}_{1ik}Y_{1ik}(d_1);\label{eq1}\\
&Y_{3ik}(d_1,d_2,d_3) = \pi^{Y_3}_{0ik}+\pi^{Y_3}_{1ik}d_1+\pi^{Y_3}_{2ik}d_2+\pi^{Y_3}_{3ik}d_3+\pi^{Y_3}_{12ik}d_1 d_2+\pi^{Y_3}_{13ik} d_1 d_3+\pi^{Y_3}_{23ik} d_2 d_3\nonumber\\&~~~~~~~~~~~~~~~~~~~~~+\pi^{Y_3}_{123ik} d_1 d_2 d_3+\theta^{Y_3}_{1ik}Y_{1ik}(d_1)+\theta^{Y_3}_{2ik}Y_{2ik}(d_1,d_2). \label{eq2}
\end{align}
The superscript on each parameter corresponds to the outcome whose model it belongs to. For the $\pi$ coefficients, the first part of the subscript corresponds to the treatment term, using shorthand for the nonempty subsets of the treatment phases $\{1,2,3\}$: 1, 2, 3, 12, 13, 23, and 123. For example, we write $\pi^{Y_3}_{12ik}$ for $\pi^{Y_3}_{\{1,2\}ik}$, the coefficient on $d_1 d_2$, and $\pi^{Y_3}_{0ik}$ denotes the intercept. For the $\theta$ coefficients, the first part of the subscript indicates the earlier outcome, $Y_1$ or $Y_2$, that the coefficient multiplies. 

In the model for $Y_{2ik}(d_1, d_2)$, the intercept $\pi^{Y_2}_{0ik}$ is the individual-specific component of $Y_{2i k}(0,0)$ not attributable to $Y_{1ik}(0)$; the coefficients $\pi^{Y_2}_{1ik}, \pi^{Y_2}_{2ik}$ and $\pi^{Y_2}_{12ik}$ are the individual-specific main effects of Phase 1 and Phase 2 treatments and their interaction effect on $Y_2$, holding $Y_{1i k}(d_1)$ fixed; and the slope $\theta^{Y_2}_{1ik}$ is the individual-specific association between $Y_{1ik}$ and $Y_{2ik}$ given $d_1$ and $d_2$. 

The model for $Y_{3ik}(d_1, d_2, d_3)$ has a similar structure but with three treatments: $\pi^{Y_3}_{1ik}, \pi^{Y_3}_{2ik}$, and $\pi^{Y_3}_{3ik}$ are the main effects of $d_1$, $d_2$, and $d_3$; $\pi^{Y_3}_{12ik}$, $\pi^{Y_3}_{13ik}$, and $\pi^{Y_3}_{23ik}$ are the pairwise interactions; and $\pi^{Y_3}_{123ik}$ is the three-way interaction, all holding $Y_{1ik}(d_1)$ and $Y_{2ik}(d_1, d_2)$ fixed. The parameters $\theta^{Y_3}_{1ik}$ and $\theta^{Y_3}_{2ik}$ represent the associations of $Y_{1ik}$ and $Y_{2ik}$, respectively, with $Y_{3ik}$, conditional on the treatments. 

Every parameter is indexed by $ik$ and is a function of $X_{ik}$ and $U_{ik}$, so treatment effects and carry-over associations may vary freely across individuals. The site-level average of every individual-specific parameter is denoted by dropping the index $i$, and the population average across sites by further dropping $k$. For example, $\pi_{1k} = \mathrm{E}(\pi_{1ik}|S_i=k)$ and $\pi_{1} = \mathrm{E}(\pi_{1k})$. 

Equations (\ref{eq1}) and (\ref{eq2}) invoke the following model-based assumptions. 

\textbf{\textit{Cross-World Independence Assumptions.}} First, the models invoke cross-world independence assumptions. That is, conditional on $X_{ik}, U_{ik}$, and $Y_{1ik}(d_1)$, the counterfactual $Y_{1ik}(d_1')$ for $d_1'\neq d_1$ carries no additional information about $Y_{2ik}(d_1, d_2)$. Likewise, conditional on $X_{ik}, U_{ik}, Y_{1ik}(d_1)$, and $Y_{2ik}(d_1,d_2)$, the counterfactuals $Y_{1ik}(d_1')$ and $Y_{2ik}(d_1',d_2')$ for $(d_1', d_2') \neq (d_1, d_2)$ carry no additional information about $Y_{3ik}(d_1, d_2, d_3)$. These assumptions are plausible because later outcomes, and the compliance decisions that shape later treatment, depend on the intermediate outcomes that are actually realized and observed, rather than on counterfactual outcomes under treatment paths that never occurred. This assumption cannot be empirically tested. 

\textbf{\textit{Functional Form Assumptions.}} Second, because the treatment terms include all main effects and interactions, the models allow the predicted outcome to vary freely across treatment sequences. The only functional form restrictions are that each later outcome is linear in the earlier outcomes and that the carry-over coefficients do not depend on the treatments received. Analysts may relax these restrictions with more flexible specifications, for example, by allowing $Y_1$ and $Y_2$ to enter the model for $Y_3$ nonlinearly, at the cost of additional predictors in the site-level models. 

\subsection{Site-Specific ITT Effects and Take-Up Rates} 
To identify $\delta_3^{\mathrm{ATE}}$, the MSMT-IV strategy exploits the within-site randomization of $D_{1ik}$ and the relationships among the ITT effects of $D_1$ on treatment receipt and on outcomes.
We first define these ITT effects. Let $ \mathrm{ITT}^{D_2}_{ik} = D_{2ik}(1) - D_{2ik}(0)$ denote the individual-specific ITT effect of $D_{1ik}$ on $D_{2ik}$, and let $\beta^{D_2}_{ik} = D_{2ik}(1)$ denote the potential Phase 2 treatment of individual $i$ in site $k$ if assigned to the experimental condition in Phase 1. These quantities may depend on the observed covariates $X_{ik}$ and the unobserved covariates $U_{ik}$. The corresponding site-level averages are 
$\mathrm{ITT}^{D_2}_{k} = \mathrm{E}(\mathrm{ITT}^{D_2}_{ik} \mid S_i = k)$ and $
\beta^{D_2}_{k} = E(\beta^{D_2}_{ik} \mid S_i = k)$. Under perfect compliance in Phase 2 at site $k$, these parameters satisfy $\mathrm{ITT}^{D_2}_{k} = \beta^{D_2}_{k} = 1$. 

Similarly, let $\mathrm{ITT}^{D_3}_{ik} = D_{3ik}(1) - D_{3ik}(0)$ and $\mathrm{ITT}^{D_2D_3}_{ik} = D_{2ik}(1)D_{3ik}(1) - D_{2ik}(0)D_{3ik}(0)$ denote the individual-specific ITT effects of $D_{1ik}$ on $D_{3ik}$ and on $D_{2ik}D_{3ik}$, respectively. Likewise, let $\beta^{D_3}_{ik} = D_{3ik}(1)$ and $\beta^{D_2D_3}_{ik} = D_{2ik}(1)D_{3ik}(1)$ denote the potential Phase 3 treatment and the product of potential Phase 2 and Phase 3 treatments, respectively, of individual $i$ if assigned to the experimental condition in Phase 1. 
The site-level averages $\mathrm{ITT}^{D_3}_{k}$, $\mathrm{ITT}^{D_2D_3}_{k}$, $\beta^{D_3}_{k}$, and $\beta^{D_2D_3}_{k}$ are defined analogously. We refer to $\beta_k^{D_2}$ and $\beta_k^{D_3}$ as the site-specific take-up rates of the experimental treatment in Phases 2 and 3, respectively, among individuals assigned to $D_1=1$, and to $\beta_k^{D_2D_3}$ as the joint take-up rate, the proportion of these individuals who receive the experimental treatment in both phases. 

Finally, let $\mathrm{ITT}^{Y_t}_{ik} = Y_{tik}(1) - Y_{tik}(0)$, $t = 1, 2, 3$, denote the individual-specific ITT effects of $D_{1ik}$ on the three outcomes, where $Y_{tik}(d)$ is the potential outcome when $D_{1ik}$ is set to $d$ and the later treatments take their potential values under that assignment. 
The site-level averages $\mathrm{ITT}^{Y_1}_{k}, \mathrm{ITT}^{Y_2}_{k}$, and $\mathrm{ITT}^{Y_3}_{k}$ are defined analogously. With full compliance in Phase 1, $\delta_{1ik} = \mathrm{ITT}^{Y_1}_{ik}$.

Table~\ref{tab:glossary} summarizes the individual-specific parameters defined in this section. Table~\ref{tab:school-params} lists the site-specific ITT effects and take-up rates.

\begin{table}[!ht]
\centering
\caption{Glossary of Individual-Specific Parameters}
\label{tab:glossary}
\footnotesize
\begin{threeparttable}
\begin{tabularx}{\textwidth}{@{}>{\raggedright\arraybackslash}p{0.15\textwidth}>{\raggedright\arraybackslash}X>{\raggedright\arraybackslash}p{0.25\textwidth}@{}}
\toprule
Parameter & Definition & Interpretation \\
\midrule
\multicolumn{3}{@{}l}{\textit{Causal estimands}} \\
$\delta_{1ik}$; $\delta_{2ik}$; $\delta_{3ik}$
  & $Y_{1ik}(1)-Y_{1ik}(0)$; \ $Y_{2ik}(1,1)-Y_{2ik}(0,0)$; \newline $Y_{3ik}(1,1,1)-Y_{3ik}(0,0,0)$
  & Cumulative effect on $Y_t$ of sustained treatment through Phase $t$, $t = 1, 2, 3$  \\
\midrule
\multicolumn{3}{@{}l}{\textit{Parameters of the theoretical models for $Y_2$ and $Y_3$}} \\
$\pi^{Y_2}_{1ik}$; $\pi^{Y_3}_{1ik}$
  & $Y_{2ik}(1,0)-Y_{2ik}(0,0)-\theta^{Y_2}_{1ik}\delta_{1ik}$; \newline
    $Y_{3ik}(1,0,0)-Y_{3ik}(0,0,0)-\theta^{Y_3}_{1ik}\delta_{1ik}$ \newline
    $\quad-\,\theta^{Y_3}_{2ik}\{Y_{2ik}(1,0)-Y_{2ik}(0,0)\}$
  & Direct effect of Phase 1 assignment on $Y_2$ or $Y_3$, not via earlier outcomes, with all later phases at control \\
$\pi^{Y_2}_{2ik}$; $\pi^{Y_3}_{2ik}$
  & $Y_{2ik}(0,1)-Y_{2ik}(0,0)$; \newline
    $Y_{3ik}(0,1,0)-Y_{3ik}(0,0,0)-\theta^{Y_3}_{2ik}\pi^{Y_2}_{2ik}$
  & Direct effect of Phase 2 treatment on $Y_2$ or on $Y_3$ not via $Y_2$, with other phases at control \\
$\pi^{Y_3}_{3ik}$
  & $Y_{3ik}(0,0,1)-Y_{3ik}(0,0,0)$
  & Phase 3 effect (earlier phases at control) \\
$\pi^{Y_2}_{12ik}$; $\pi^{Y_3}_{12ik}$
  & $\{Y_{2ik}(1,1)-Y_{2ik}(1,0)\}-\{Y_{2ik}(0,1)-Y_{2ik}(0,0)\}$; \newline
    $\{Y_{3ik}(1,1,0)-Y_{3ik}(1,0,0)\}-\{Y_{3ik}(0,1,0)-Y_{3ik}(0,0,0)\}$ \newline
    $\quad-\,\theta^{Y_3}_{2ik}\pi^{Y_2}_{12ik}$
  & Phase 1 $\times$ Phase 2 interaction effect on $Y_2$ or on $Y_3$ not via $Y_2$ \\
$\pi^{Y_3}_{13ik}$; $\pi^{Y_3}_{23ik}$
  & $\{Y_{3ik}(1,0,1)-Y_{3ik}(1,0,0)\}-\{Y_{3ik}(0,0,1)-Y_{3ik}(0,0,0)\}$; \newline
    $\{Y_{3ik}(0,1,1)-Y_{3ik}(0,1,0)\}-\{Y_{3ik}(0,0,1)-Y_{3ik}(0,0,0)\}$
  & Phase 1 $\times$ Phase 3 or Phase 2 $\times$ Phase 3 interaction effect on $Y_3$ \\
$\pi^{Y_3}_{123ik}$
  & $[\{Y_{3ik}(1,1,1)-Y_{3ik}(1,1,0)\}-\{Y_{3ik}(1,0,1)-Y_{3ik}(1,0,0)\}]$ \newline
    $\quad-\,[\{Y_{3ik}(0,1,1)-Y_{3ik}(0,1,0)\}-\{Y_{3ik}(0,0,1)-Y_{3ik}(0,0,0)\}]$
  & Three-way interaction effect of Phase 1--3 treatments on $Y_3$ \\
$\theta^{Y_2}_{1ik}$; $\theta^{Y_3}_{1ik}$; $\theta^{Y_3}_{2ik}$
  & Coefficients of $Y_{1ik}(d_1)$ in model (\ref{eq1}), and of $Y_{1ik}(d_1)$ and $Y_{2ik}(d_1,d_2)$ in model (\ref{eq2})
  & Association between an earlier and a later outcome, given treatment history \\
\midrule
\multicolumn{3}{@{}l}{\textit{ITT and take-up parameters}} \\
$\mathrm{ITT}^{D_2}_{ik}$; $\mathrm{ITT}^{D_3}_{ik}$
  & $D_{2ik}(1)-D_{2ik}(0)$; \ $D_{3ik}(1)-D_{3ik}(0)$
  & ITT effect of $D_{1ik}$ on $D_{2ik}$ or $D_{3ik}$ \\
$\mathrm{ITT}^{D_2D_3}_{ik}$
  & $D_{2ik}(1)D_{3ik}(1)-D_{2ik}(0)D_{3ik}(0)$
  & ITT effect of $D_{1ik}$ on $D_{2ik}D_{3ik}$ \\
$\beta^{D_2}_{ik}$; $\beta^{D_3}_{ik}$
  & $D_{2ik}(1)$; \ $D_{3ik}(1)$
  & Phase 2 or Phase 3 receipt when $D_{1ik}=1$ \\
$\beta^{D_2D_3}_{ik}$
  & $D_{2ik}(1)D_{3ik}(1)$
  & Receipt of treatment in both Phases 2 and 3 when $D_{1ik}=1$ \\
$\mathrm{ITT}^{Y_1}_{ik}$; $\mathrm{ITT}^{Y_2}_{ik}$; \newline $\mathrm{ITT}^{Y_3}_{ik}$
  & $Y_{1ik}(1)-Y_{1ik}(0)$; \ $Y_{2ik}(1)-Y_{2ik}(0)$; \ $Y_{3ik}(1)-Y_{3ik}(0)$
  & ITT effect of $D_{1ik}$ on $Y_1$, $Y_2$, $Y_3$; $\mathrm{ITT}^{Y_1}_{ik}=\delta_{1ik}$ \\
\bottomrule
\end{tabularx}
\begin{tablenotes}[flushleft]
\footnotesize
\item \raggedright \textit{Note.} All individual-specific parameters may depend on $X_{ik}$ and $U_{ik}$. Site-specific parameters drop $i$ (e.g., $\pi^{Y_3}_{1k}=\mathrm{E}(\pi^{Y_3}_{1ik}\mid S_i=k)$), and population parameters further drop $k$ (e.g., $\pi^{Y_3}_{1}=\mathrm{E}(\pi^{Y_3}_{1k})$).
\end{tablenotes}
\end{threeparttable}
\end{table}

\begin{table}[!ht]
\centering
\caption{Notation of Site-Level Parameters}
\label{tab:school-params}
\small
\begin{tabular}{lcccccc}
\hline
Variable $R$ & $D_2$ & $D_3$ & $D_2D_3$ & $Y_1$ & $Y_2$ & $Y_3$\\
\hline
ITT effect & $\mathrm{ITT}_k^{D_2}$ & $\mathrm{ITT}_k^{D_3}$ & $\mathrm{ITT}_k^{D_2D_3}$ & $\mathrm{ITT}_k^{Y_1}$ & $\mathrm{ITT}_k^{Y_2}$ & $\mathrm{ITT}_k^{Y_3}$\\
Take-up rate & $\beta_k^{D_2}$ & $\beta_k^{D_3}$ & $\beta_k^{D_2D_3}$ & -- & -- & --\\
\hline
\end{tabular}
\end{table}

\subsection{Identification Assumptions}

We invoke the following assumptions for identifying the cumulative ATE $\delta_3^{\mathrm{ATE}}$.

\begin{assumption}\label{ass1}
Within-site ignorable Phase 1 treatment assignment. The Phase 1
treatment assignment $D_1$ is independent of all the potential outcomes in each site:
\[\left\{\begin{aligned}
&Y_{1 i k}(0), D_{2 i k}(0), Y_{2 i k}(0), D_{3 i k}(0), Y_{3i k}(0),\\ &Y_{1 i k}(1), D_{2 i k}(1), Y_{2 i k}(1), D_{3 i k}(1), Y_{3ik}(1)\end{aligned}\right\} \independent D_{1i k} \mid S_{i}=k.
\]
\end{assumption}

This assumption is guaranteed by the multisite randomized design.

\begin{assumption}\label{ass2}
\textit{Within-site zero covariance.} Within each site, 
the following covariances equal zero:
\begin{itemize}[label={}]
\item \textit{(i) Between treatment effects and compliance}:
\begin{align*}
&\mathrm{Cov}(\pi^{Y_2}_{2ik},\, \mathrm{ITT}^{D_2}_{ik}) = 0, \quad
  \mathrm{Cov}(\pi^{Y_2}_{12ik},\, \beta^{D_2}_{ik}) = 0, \\
&\mathrm{Cov}(\pi^{Y_3}_{2ik},\, \mathrm{ITT}^{D_2}_{ik}) = 0, \quad
  \mathrm{Cov}(\pi^{Y_3}_{3ik},\, \mathrm{ITT}^{D_3}_{ik}) = 0, \\
&\mathrm{Cov}(\pi^{Y_3}_{12ik},\, \beta^{D_2}_{ik}) = 0, \quad
  \mathrm{Cov}(\pi^{Y_3}_{13ik},\, \beta^{D_3}_{ik}) = 0, 
\\ & \mathrm{Cov}(\pi^{Y_3}_{23ik},\, \mathrm{ITT}^{D_2D_3}_{ik}) = 0, \\ &
  \mathrm{Cov}(\pi^{Y_3}_{123ik},\, \beta^{D_2D_3}_{ik}) = 0. 
\end{align*}
\item \textit{(ii) Between carry-over coefficients and intermediate ITTs:}
\begin{align*}
\quad \mathrm{Cov}(\theta^{Y_2}_{1ik},\, \mathrm{ITT}^{Y_1}_{ik}) = 0, \quad
  \mathrm{Cov}(\theta^{Y_3}_{2ik},\, \mathrm{ITT}^{Y_2}_{ik}) = 0.
\end{align*}
\item \textit{(iii) Between carry-over coefficients and intermediate cumulative treatment effects:}
\begin{align*}
\mathrm{Cov}(\theta_{1ik}^{Y_3},\, \delta_{1ik}) = 0, \quad
  \mathrm{Cov}(\theta_{2ik}^{Y_3},\, \delta_{2ik}) = 0.
\end{align*}
\end{itemize}
\end{assumption}

Assumption 2 imposes a set of within-site zero covariance conditions, which can be understood as three related families of requirements. The first family requires that individual-level treatment effect heterogeneity is unrelated to individual-level compliance behavior within each site, that is, students who would benefit more (or less) from treatment in a given phase are not systematically more (or less) likely to comply with their treatment assignment in that or subsequent phases. The second family requires that the degree to which an individual's intermediate outcome carries over to shape a later outcome is unrelated to how strongly the Phase 1 assignment shifts that intermediate outcome. For instance, $\text{Cov}(\theta^{Y_2}_{1ik}, \text{ITT}^{Y_1}_{ik}) = 0$ requires that students whose kindergarten achievement has a stronger association with Grade 1 achievement are not also those whose kindergarten achievement is more responsive to the initial class size assignment. The third family requires that the strength of this carry-over effect is also unrelated to the individual-level cumulative treatment effect on the intermediate outcome itself. For example, $\text{Cov}(\theta^{Y_3}_{2ik}, \delta_{2ik}) = 0$ requires that students for whom $Y_2$ has a stronger association with the final outcome $Y_3$ are not also those who experience a larger individual-level cumulative treatment effect on $Y_2$. Assumption \ref{ass2} is plausible when compliance decisions and the carry-over of outcomes across phases are not driven by individual-level characteristics that also moderate treatment effects.

\begin{assumption}\label{ass3}
\textit{Between-site independence.} Across sites, 
the following independence conditions hold:
\begin{itemize}[label={}]
\item \textit{(i) Between carry-over coefficients and site-level ATEs on 
intermediate outcomes:}
\begin{align*}
\theta^{Y_2}_{1k} \independent \delta^{\mathrm{ATE}}_{1k}, \quad
\theta^{Y_3}_{1k} \independent \delta^{\mathrm{ATE}}_{1k}, \quad
\theta^{Y_3}_{2k} \independent \delta^{\mathrm{ATE}}_{2k}.
\end{align*}
\item \textit{(ii) Between effect parameters for $Y_2$ and 
site-level compliance and ITT vectors:}\\
$\pi^{Y_2}_{1k}$, $\pi^{Y_2}_{2k}$, $\pi^{Y_2}_{12k}$, and 
$\theta^{Y_2}_{1k}$ are each independent of the random vector
\begin{align*}
\bigl(\mathrm{ITT}^{D_2}_k,\, \beta^{D_2}_{k},\, 
\mathrm{ITT}^{Y_1}_k\bigr).
\end{align*}
\item \textit{(iii) Between effect parameters for $Y_3$ and 
site-level compliance and ITT vectors:}\\
$\pi^{Y_3}_{1k}$, $\pi^{Y_3}_{2k}$, $\pi^{Y_3}_{3k}$, 
$\pi^{Y_3}_{12k}$, $\pi^{Y_3}_{13k}$, $\pi^{Y_3}_{23k}$, 
$\pi^{Y_3}_{123k}$, $\theta^{Y_3}_{1k}$, and $\theta^{Y_3}_{2k}$ 
are each independent of the vector
\begin{align*}
\bigl(\mathrm{ITT}^{D_2}_k,\, \mathrm{ITT}^{D_3}_k,\, 
\beta^{D_2}_{k},\, \beta^{D_3}_{k},\, \mathrm{ITT}^{D_2D_3}_k,\, 
\beta^{D_2D_3}_k,\, \mathrm{ITT}^{Y_1}_k,\, 
\mathrm{ITT}^{Y_2}_k\bigr).
\end{align*}
\end{itemize}
\end{assumption}

Assumption \ref{ass3} imposes a set of between-site independence conditions, 
which can also be understood as three related families of requirements. 
The first family requires that, across sites, the degree to which 
an intermediate outcome carries over to influence a later outcome 
is independent of the site-level average treatment effect on that 
intermediate outcome. For example, $\theta^{Y_2}_{1k} \independent 
\delta^{\mathrm{ATE}}_{1k}$ requires that schools where Phase 1 
treatment has a larger average effect on $Y_1$ are not also schools 
where $Y_1$ exerts a stronger influence on $Y_2$. The second and 
third families extend this logic to the full set of treatment effect 
and carry-over parameters for $Y_2$ and $Y_3$, respectively, 
requiring that these parameters are each independent of the 
site-level compliance rates and ITT effects that serve as the 
identifying instruments in the MSMT-IV strategy. 

\begin{assumption}\label{ass4}
\textit{Sufficient between-site variation}. For each of the site-level models (\ref{eq5}) and (\ref{eq6}), the vector of predictors, excluding the intercept, has a finite, positive-definite covariance matrix across sites.
\end{assumption}

This assumption requires that the site-specific ITT effects and take-up rates exhibit sufficient independent variation across sites. Equivalently, no predictor is constant across sites or an exact affine combination of the other predictors. This condition allows the population coefficients in each site-level model to be uniquely identified.

In our previous work on two-phase treatments, we showed that under the above assumptions,
\[
\delta^{\mathrm{ATE}}_2 = \pi^{\mathrm{Y_2}}_{1}+\pi^{\mathrm{Y_2}}_{2}+\pi^{\mathrm{Y_2}}_{12}+\theta_1^{Y_2}\delta^{\mathrm{ATE}}_1,
\]
or equivalently, we can write the cumulative $\delta^{\mathrm{ATE}}_2$ as the sum of two components:

\begin{equation}
\delta^{\mathrm{ATE}}_2
=A_2+B_2.
\label{eq3}
\end{equation}

\noindent Here $A_2=\sum_{\substack{C_2\subseteq\{1,2\}\\C_2\neq\emptyset}}\pi^{Y_2}_{C_2}$ collects the contributions of the treatment main effects and their interaction to $Y_2$, with $C_2$ being any nonempty subset of $\{1, 2\}$, 
while $B_2=\theta_1^{Y_2}\delta^{\mathrm{ATE}}_1$ captures the carry-over of the Phase 1 treatment effect through $Y_1$. This decomposition extends to the three-phase setting. 

\begin{theorem}\label{theorem}
Under the theoretical models~\eqref{eq1} and~\eqref{eq2} and Assumptions~\ref{ass1}--\ref{ass4}, the cumulative ATE of the three-phase intervention decomposes into two components:
\begin{equation}
\delta_3^{\mathrm{ATE}}=A_3+B_3,
\label{eq4}
\end{equation}
where
\[
A_3 = \sum_{\substack{C_3\subseteq\{1,2,3\}\\C_3\neq\emptyset}}\pi^{Y_3}_{C_3}
\quad\text{and}\quad
B_3 = \sum_{j=1}^{2}\theta_j^{Y_3}\delta_j^{\mathrm{ATE}}
\]
\end{theorem}

\noindent Here $A_3$ collects the contributions of all
treatment main effects and interactions, and $B_3$ captures the carry-over of earlier cumulative treatment effects through the intermediate outcomes.

\subsection{Reduced-Form Models for the ITT Effects}
To identify the parameters involved in the formula for the cumulative ATE presented in equation (\ref{eq4}), we derive the reduced-form models for $Y_1$, $Y_2$, and $Y_3$.

\textit{Reduced-form model for $Y_1$.} Under Assumption \ref{ass1} and full compliance in Phase 1 treatment, the ATE of $D_1$ on $Y_1$ is equal to the ITT of $D_1$ on $Y_1$ in each site $k$, i.e., $ \delta_{1k}^{\text{ATE}}=\mathrm{ITT}_{k}^{Y_1} $, and is identified by the coefficient of $D_{1ik}$ in the ordinary least squares regression of $Y_{1ik}$ on $D_{1ik}$.

To express the remaining models compactly, let $\mathbf z_{tk}$
collect the site-level predictors, including the intercept, and let
$\boldsymbol\eta_{tk}$ collect their corresponding site-specific
coefficients, for $t=2,3$. Specifically, define
$\mathbf z_{2k}=(1,\mathrm{ITT}^{D_2}_k,\beta^{D_2}_k,
\mathrm{ITT}^{Y_1}_k)^\top$ and
$\boldsymbol\eta_{2k}=(\pi^{Y_2}_{1k},\pi^{Y_2}_{2k},
\pi^{Y_2}_{12k},\theta^{Y_2}_{1k})^\top$. For $Y_3$, define
$\mathbf z_{3k}=(1,\allowbreak
\mathrm{ITT}^{D_2}_k,\allowbreak
\mathrm{ITT}^{D_3}_k,\allowbreak
\beta^{D_2}_k,\allowbreak
\beta^{D_3}_k,\allowbreak
\mathrm{ITT}^{D_2D_3}_k,\allowbreak
\beta^{D_2D_3}_k,\allowbreak
\mathrm{ITT}^{Y_1}_k,\allowbreak
\mathrm{ITT}^{Y_2}_k)^\top$ and
$\boldsymbol\eta_{3k}=(\pi^{Y_3}_{1k},\allowbreak
\pi^{Y_3}_{2k},\allowbreak
\pi^{Y_3}_{3k},\allowbreak
\pi^{Y_3}_{12k},\allowbreak
\pi^{Y_3}_{13k},\allowbreak
\pi^{Y_3}_{23k},\allowbreak
\pi^{Y_3}_{123k},\allowbreak
\theta^{Y_3}_{1k},\allowbreak
\theta^{Y_3}_{2k})^\top$. The entries of $\mathbf z_{tk}$ are the intercept, treatment ITT
effects, take-up rates, and earlier-outcome ITT effects. The
coefficients in $\boldsymbol\eta_{tk}$ follow the same order.
As before, dropping the site index denotes population averages:
$\boldsymbol\eta_t=\mathrm{E}(\boldsymbol\eta_{tk})$.

\textit{Reduced-form model for $Y_2$.}
As we show in Section S2 of the supplementary material, under
Assumptions~\ref{ass1} and~\ref{ass2}, the site-specific ITT effect
of $D_1$ on $Y_2$ is
\[
\mathrm{ITT}^{Y_2}_k
=
\mathbf z_{2k}^{\top}\boldsymbol\eta_{2k}.
\]
Under Assumption~\ref{ass1}, $\mathrm{ITT}^{Y_2}_k$ is identified
by the coefficient of $D_{1ik}$ in the ordinary least squares
regression of $Y_{2ik}$ on $D_{1ik}$ within site $k$.

\textit{Reduced-form model for $Y_3$.}
As we show in Section S2 of the supplementary material, under
Assumptions~\ref{ass1} and~\ref{ass2}, the site-specific ITT effect
of $D_1$ on $Y_3$ is
\[
\mathrm{ITT}^{Y_3}_k
=
\mathbf z_{3k}^{\top}\boldsymbol\eta_{3k}.
\]
Under Assumption~\ref{ass1}, $\mathrm{ITT}^{Y_3}_k$ is identified
by the coefficient of $D_{1ik}$ in the ordinary least squares
regression of $Y_{3ik}$ on $D_{1ik}$ within site $k$.

\textit{Site-level population model for $\mathrm{ITT}^{Y_2}_k$.}
In deriving the reduced-form model for $Y_2$, we have shown that
$\mathrm{ITT}^{Y_2}_k$ is a function of
$\mathrm{ITT}^{D_2}_k$, $\beta^{D_2}_k$, and
$\mathrm{ITT}^{Y_1}_k$, with site-specific coefficients.
Writing each coefficient as its population mean plus its deviation
from that mean,
$\boldsymbol\eta_{2k}
=\boldsymbol\eta_2+(\boldsymbol\eta_{2k}-\boldsymbol\eta_2)$,
gives
\begin{equation}
\mathrm{ITT}^{Y_2}_k
=
\mathbf z_{2k}^{\top}\boldsymbol\eta_2
+
\epsilon^{Y_2}_k,
\label{eq5}
\end{equation}
where
$\epsilon^{Y_2}_k
=\mathbf z_{2k}^{\top}
(\boldsymbol\eta_{2k}-\boldsymbol\eta_2)$.
Thus, the deviations of the site-specific coefficients from their
population means, multiplied by their corresponding predictors,
are collected in the residual. Under Assumption~\ref{ass3},
$\epsilon^{Y_2}_k$ has mean zero 
and is uncorrelated with the predictors $\mathbf z_{2k}$ in
model~\eqref{eq5}. Because the outcome ITT effect
and the predictors are identified within each site,
Assumption~\ref{ass4} then ensures that the population coefficient
vector $\boldsymbol\eta_2$ is uniquely identified.
These coefficients, together with the identified
$\delta_1^{\mathrm{ATE}}$, identify $A_2$ and $B_2$, yielding
$\delta_2^{\mathrm{ATE}}=A_2+B_2$ through Equation~\eqref{eq3}.

\textit{Site-level population model for $\mathrm{ITT}^{Y_3}_k$.}
Following the reduced-form model for $Y_3$, we apply the same
decomposition to obtain
\begin{equation}
\mathrm{ITT}^{Y_3}_k
=
\mathbf z_{3k}^{\top}\boldsymbol\eta_3
+
\epsilon^{Y_3}_k,
\label{eq6}
\end{equation}
where
$\epsilon^{Y_3}_k
=\mathbf z_{3k}^{\top}
(\boldsymbol\eta_{3k}-\boldsymbol\eta_3)$.
Under Assumption~\ref{ass3}, $\epsilon^{Y_3}_k$ has mean zero
and is uncorrelated with the predictors collected in
$\mathbf z_{3k}$ in model~\eqref{eq6}. Because the outcome ITT
effect and the predictors are identified within each site,
Assumption~\ref{ass4} ensures that the population coefficient
vector $\boldsymbol\eta_3$ is uniquely identified.
These coefficients, together with the identified
$\delta_1^{\mathrm{ATE}}$ and $\delta_2^{\mathrm{ATE}}$,
identify $A_3$ and $B_3$, yielding
$\delta_3^{\mathrm{ATE}}=A_3+B_3$ through Equation~\eqref{eq4}.

\begin{figure}[!htbp]
\centering
\includegraphics[width=\textwidth]{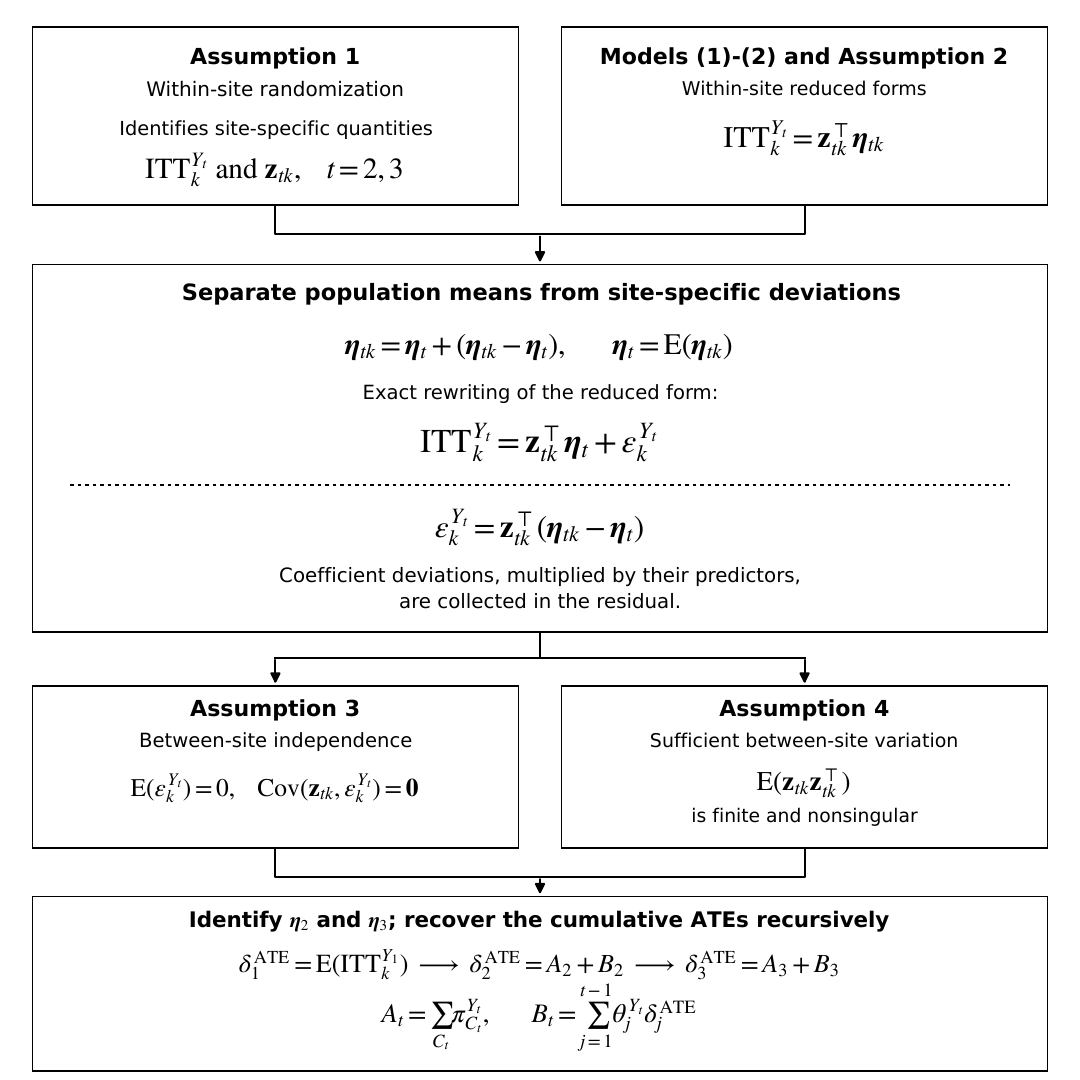}
\caption{Identification of the cumulative ATE on $Y_t$ for $t=2,3$. }
\label{fig:identification-workflow}
\end{figure}

\textit{Overview of the Identification Strategy.} Figure~\ref{fig:identification-workflow} summarizes the identification
argument. Under Assumption~\ref{ass1}, within-site randomization identifies the site-specific ITT
effects and take-up rates. Under Assumption~\ref{ass2}, these quantities
are linked by reduced-form models with site-specific coefficients.
We write each coefficient as its population mean plus a deviation,
collecting the deviations multiplied by their corresponding predictors
in the residual. Under Assumption~\ref{ass3}, the residual has mean zero
and is uncorrelated with the predictors. Together with sufficient
between-site variation (Assumption~\ref{ass4}), this identifies the
population coefficients $\boldsymbol\eta_2$ and $\boldsymbol\eta_3$
from regressions across sites. Starting from
$\delta_1^{\mathrm{ATE}}=\mathrm{E}(\mathrm{ITT}^{Y_1}_k)$, these
coefficients successively determine $A_2$ and $B_2$, and then $A_3$
and $B_3$, yielding $\delta_2^{\mathrm{ATE}}=A_2+B_2$ and
$\delta_3^{\mathrm{ATE}}=A_3+B_3$.

\section{Estimation and Inference} %
Under Assumptions \ref{ass1}-\ref{ass4}, we estimate $\delta_3^{\mathrm{ATE}}$ in four steps. 
In Step 1, because the Phase 1 treatment assignment $D_1$ is randomized within each site, comparing the $D_1=1$ and $D_1=0$ groups yields unbiased estimates of site-specific ITT effects of $D_1$ on $D_2$, $D_3$, and $D_2D_3$ and on the three outcomes $Y_1$, $Y_2$, and $Y_3$. The same design also yields unbiased estimates of the take-up rates of $D_2$, $D_3$, and $D_2D_3$ among individuals assigned to $D_1=1$. 
In Step 2, the between-site variation in these site-specific ITT effects and take-up rates allows us to estimate the coefficients $\pi's$ and $\theta's$ in the site-level regression models (\ref{eq5}) and (\ref{eq6}). We employ the LASSO to select interaction terms in model (\ref{eq6}). 
In Step 3, averaging the site-specific ITT effects of $D_1$ on $Y_1$ over all the sites, we obtain an estimate of $\delta_1^{\mathrm{ATE}}$. Following equation (\ref{eq3}), we combine the $\pi's$ and $\theta's$ estimated in Step 2 with the estimate of $\delta_1^{\mathrm{ATE}}$ to obtain an estimate of $\delta_2^{\mathrm{ATE}}$. Subsequently, following equation (\ref{eq4}), we combine the estimated $\pi's$ and $\theta's$ with the estimated $\delta_1^{\mathrm{ATE}}$ and $\delta_2^{\mathrm{ATE}}$ to obtain an estimate of the three-phase cumulative ATE $\delta_3^{\mathrm{ATE}}$. 
In Step 4, we use school jackknife to construct confidence intervals that account for both the sampling uncertainty carried over from Steps 1 and 2 and the data-driven selection of interaction terms in Step 2.

\medskip
\noindent\textbf{Step 1. Site-specific ITT effects and take-up rates.}
Within each site $k=1,\ldots,K$, we regress each time-varying outcome and each phase 2 and phase 3 treatment on the Phase 1 treatment assignment $D_1$. Let $R\in\{Y_1,\,Y_2,\,Y_3,\,D_2,\,D_3,\,D_2D_3\}$:
\begin{equation}
R_{ik} = a_k^{R} + \mathrm{ITT}_k^{R} D_{1ik} + u_{ik}^{R},
\label{eq:step1-ols}
\end{equation}
We fit this model by OLS to the data on individuals $i=1,\ldots,n_k$ in site $k$, where $n_k$ is the number of individuals in that site. 
With $D_1$ coded 0/1, the slope $\mathrm{ITT}_k^{R}$ is the ITT effect of $D_1$ on $R$ in site $k$. In particular, $\mathrm{ITT}_k^{Y_1} = \delta_{1k}^{\mathrm{ATE}}$. 
For the treatment indicators $R\in\{D_2,D_3,D_2D_3\}$, $a_k^{R}+\mathrm{ITT}_k^{R}$ is the mean of $R$ in the $D_1=1$ group of that site and thus the site-specific take-up rate among individuals assigned to $D_1=1$, which we denote by $\beta_k^{R}$. We estimate these site-level parameters from the OLS fit of \eqref{eq:step1-ols} as $\widehat{\mathrm{ITT}}_k^{R}$ and $\hat\beta_k^{R}=\hat a_k^{R}+\widehat{\mathrm{ITT}}_k^{R}$.

\smallskip
\noindent\textbf{Step 2-1. Site-level model of the ITT effect on $Y_2$.}
Fitting the site-level regression model (\ref{eq5}) to the Step-1 estimates $\widehat{\mathrm{ITT}}_k^{Y_2}$ and $\widehat{\mathbf z}_{2k}=(1,\widehat{\mathrm{ITT}}^{D_2}_k,\hat\beta^{D_2}_k,
\widehat{\mathrm{ITT}}^{Y_1}_k)^\top$, we estimate the coefficients $\boldsymbol\eta_{2}=(\pi^{Y_2}_{1},\pi^{Y_2}_{2},
\pi^{Y_2}_{12},\theta^{Y_2}_{1})^\top$ by site-level OLS:

\begin{equation}
\widehat{\mathrm{ITT}}_k^{Y_2}
= \widehat{\mathbf z}_{2k}^{\top}\boldsymbol\eta_2
+\widehat{\epsilon}_k^{Y_2}.
\label{eq:step21-ols}
\end{equation}

\smallskip
\noindent\textbf{Step 2-2. Site-level model of the ITT effect on $Y_3$ with LASSO selection of interaction terms.}
We then fit the site-level regression model (\ref{eq6}) to the Step-1 estimates, $\widehat{\mathrm{ITT}}_k^{Y_3}$ and $\widehat{\mathbf z}_{3k}=(1,\widehat{\mathrm{ITT}}^{D_2}_k,\hat\beta^{D_2}_k,\widehat{\mathrm{ITT}}^{D_3}_k,\hat\beta^{D_3}_k,\widehat{\mathrm{ITT}}^{{D_2}{D_3}}_k,\hat\beta^{{D_2}{D_3}}_k,
\widehat{\mathrm{ITT}}^{Y_1}_k,\widehat{\mathrm{ITT}}^{Y_2}_k)^\top$, to estimate $\boldsymbol\eta_{3}=(\pi^{Y_3}_{1},\pi^{Y_3}_{2},
\pi^{Y_3}_{12},\pi^{Y_3}_{3},\pi^{Y_3}_{13},
\pi^{Y_3}_{23},\pi^{Y_3}_{123},\theta^{Y_3}_{1},\theta^{Y_3}_{2})^\top$: 
\begin{equation}
\begin{aligned}
\widehat{\mathrm{ITT}}_k^{Y_3}
={}&
\widehat{\mathbf z}_{3k}^{\top}\boldsymbol\eta_3
+\widehat{\epsilon}_k^{Y_3}.
\end{aligned}
\label{eq:step22-full}
\end{equation}
$\boldsymbol\eta_3$ has nine coefficients to be estimated from $K$ site-level observations. In multisite studies, the number of sites is often modest, and the four interaction regressors ($\hat\beta_k^{D_2}$, $\hat\beta_k^{D_3}$, $\widehat{\mathrm{ITT}}_k^{D_2D_3}$, $\hat\beta_k^{D_2D_3}$) tend to be highly correlated with the main-effect regressors. Fitting \eqref{eq:step22-full} directly by OLS can therefore yield unstable estimates. 
Instead, we use the LASSO \citep{Tibshirani1996} to select which interaction terms to retain, penalizing only the four interaction coefficients $\pi_{12}^{Y_3}$, $\pi_{13}^{Y_3}$, $\pi_{23}^{Y_3}$, and $\pi_{123}^{Y_3}$. 
The rest of the coefficients are left unpenalized and therefore always remain in the model.
The LASSO estimates of the coefficients in \eqref{eq:step22-full} minimize 
\begin{equation}
\frac{1}{2K}\sum_{k=1}^K
\left(e_k^{Y_3}\right)^2
+
\lambda\left(
|\pi_{12}^{Y_3}|+|\pi_{13}^{Y_3}|+|\pi_{23}^{Y_3}|+|\pi_{123}^{Y_3}|
\right),
\label{eq:lasso-raw}
\end{equation}
over all nine coefficients, where $e_k^{Y_3}$ is the difference between $\widehat{\mathrm{ITT}}_k^{Y_3}$ and the right-hand side of \eqref{eq:step22-full} without $\epsilon_k^{Y_3}$, $\lambda \ge 0$ is a tuning parameter. One may standardize the penalized interaction coefficients as described in the supplementary material. Setting $\lambda = 0$ gives the OLS fit of \eqref{eq:step22-full}. Larger values of $\lambda$ shrink the four interaction coefficients more strongly toward zero and set more of them exactly to zero. 
We choose $\lambda$ by leave-one-site-out cross-validation with the one-standard-error rule (i.e., picking the largest $\lambda$ within one standard error of the minimum), which favors a sparser and often more stable model when $K$ is small. 
We denote the chosen value by $\lambda^\star$. The indices of the interaction terms whose coefficients are nonzero at $\lambda^\star$ form the selected set $\hat{C}\subseteq\{12,\,13,\,23,\,123\}$. Implementation details are given in Section~S3 of the supplementary material. Finally, we refit \eqref{eq:step22-full} by OLS, retaining all unpenalized terms and only the interaction terms indexed by $\hat{C}$, to obtain the coefficient estimates to use in Step 3. 

\medskip
\noindent\textbf{Step 3. Compute an estimate of the three-phase cumulative ATE $\delta_3^{\mathrm{ATE}}$.}
Using $\widehat{\mathrm{ITT}}_k^{Y_1}$ obtained from Step 1, we first estimate the Phase-1 ATE 
$\delta_1^{\mathrm{ATE}}$ by $K^{-1}\sum_{k=1}^{K}\widehat{\mathrm{ITT}}_k^{Y_1}$.
We then estimate the ATE of the first two phases following equation (\ref{eq3}).
Lastly, we obtain an estimate of the three-phase cumulative ATE following equation (\ref{eq4}):
\begin{equation}
\begin{aligned}
\hat\delta_2^{\mathrm{ATE}}=\hat{A}_2+\hat{B}_2,
\\
\hat\delta_3^{\mathrm{ATE}}
=\hat{A}_3+\hat{B}_3.
\end{aligned}
\label{eq:delta-ate}
\end{equation}

\medskip
\noindent\textbf{Step 4. Site-level jackknife inference.}
Since the site-specific estimates from Step~1 enter both Steps~2 and~3, conventional regression standard errors treat estimated quantities as fixed and hence understate the uncertainty in $\hat\delta_3^{\mathrm{ATE}}$. When LASSO is used in Step~2-2, the choice of interaction terms is also data-dependent. We therefore use a site-level jackknife procedure \citep{mackinnon2023fast}. For each site $k=1,\ldots,K$, we proceed as follows:
\begin{enumerate}
\item[(a)] Omit site $k$ and all its individuals. Retain the Step~1 estimates for the remaining $K-1$ sites, and recompute the Phase-1 ATE estimate using those sites $(K-1)^{-1}\sum_{-k}\widehat{\mathrm{ITT}}_{k'}^{Y_1}$.

\item[(b)] Refit the Step~2-1 model \eqref{eq:step21-ols} and the Step~2-2 model \eqref{eq:step22-full} using the remaining $K-1$ sites. For the LASSO estimator, repeat the selection of interaction terms in Step~2-2 using the tuning parameter $\lambda^\star$ chosen from these remaining sites, then refit the selected model by OLS.

\item[(c)] Using the estimates from (a) and (b), apply Equation~\eqref{eq:delta-ate} to recompute the two-phase cumulative ATE estimate $\hat\delta_{2,(-k)}^{\mathrm{ATE}}$ and then the three-phase ATE estimate $\hat\delta_{3,(-k)}^{\mathrm{ATE}}$.
\end{enumerate}

Let $\bar\delta_{3,(-\cdot)}^{\mathrm{ATE}}=K^{-1}\sum_{k=1}^{K}\hat\delta_{3,(-k)}^{\mathrm{ATE}}$ denote the mean of the $K$ deletion estimates. The site-level jackknife standard error is
\[
\widehat{\mathrm{SE}}_{\mathrm J}
=
\left\{
\frac{K-1}{K}\sum_{k=1}^{K}
\left(
\hat\delta_{3,(-k)}^{\mathrm{ATE}}
-\bar\delta_{3,(-\cdot)}^{\mathrm{ATE}}
\right)^2
\right\}^{1/2}.
\]
We center the interval at the full-sample estimate $\hat\delta_3^{\mathrm{ATE}}$ and use the $97.5$th percentile of either the standard normal distribution or the $t$ distribution with $K-1$ degrees of freedom \citep{mackinnon2023fast} as the critical value. The resulting approximate $95\%$ confidence intervals are
\[
\left[
\hat\delta_3^{\mathrm{ATE}}
-z_{0.975}\widehat{\mathrm{SE}}_{\mathrm J},
\quad
\hat\delta_3^{\mathrm{ATE}}
+z_{0.975}\widehat{\mathrm{SE}}_{\mathrm J}
\right],
\]
or
\[
\left[
\hat\delta_3^{\mathrm{ATE}}
-t_{K-1,0.975}\widehat{\mathrm{SE}}_{\mathrm J},
\quad
\hat\delta_3^{\mathrm{ATE}}
+t_{K-1,0.975}\widehat{\mathrm{SE}}_{\mathrm J}
\right].
\]

\section{Extension to Interventions with More than Three Phases}
The three-phase framework extends naturally to interventions with any finite number of phases $T>3$. In this general case, the causal estimand of interest is the cumulative ATE of the $T$-phase intervention, $\delta_T^{\mathrm{ATE}}$, which compares sustained treatment with sustained control through Phase $T$. 

Let $C_t$ denote any nonempty subset of $\{1,\cdots,t\}$. Generalizing the theoretical models for Phase-2 and Phase-3 outcomes in Equations (\ref{eq1}) and (\ref{eq2}), we specify
\begin{equation}\label{eq:phaseT}
Y_{tik}(d_1,\ldots,d_t)
=
\pi^{Y_t}_{0ik}
+
\sum_{\substack{C_t\subseteq\{1,\ldots,t\}\\C_t\neq\emptyset}}
\pi^{Y_t}_{C_tik}\prod_{c\in C_t}d_c
+
\sum_{j=1}^{t-1}
\theta^{Y_t}_{jik}Y_{jik}(d_1,\ldots,d_j),
\qquad t=2,\ldots,T.
\end{equation}
The model includes all treatment main effects and interactions through Phase $t$, together with carry-over effects from earlier outcomes. As in the three-phase setting, later treatment receipt may depend on prior treatments and outcomes, as well as measured and unmeasured confounders.

For each nonempty subset \(C_t\subseteq\{2,\ldots,t\}\), we define the corresponding product of later-phase treatment indicators as
$
R_{C_t,ik}=\prod_{c\in C_t}D_{cik}.
$
Let \(\mathrm{ITT}^{R_{C_t}}_k\) denote the site-specific ITT effect of Phase 1 assignment on $R_{C_t,ik}$, and let
$
\beta_k^{R_{C_t}}
=
\mathrm E(R_{C_t,ik}\mid D_{1ik}=1,S_i=k)
$
denote the site-specific take-up rate of this treatment combination among individuals assigned to \(D_1=1\). For example, \(C_t=\{2,3\}\) gives \(R_{C_t}=D_2D_3\), with corresponding site-specific ITT effect \(\mathrm{ITT}^{D_2D_3}_k\) and site-specific take-up rate \(\beta_k^{D_2D_3}\).

Identification of $\delta_T^{\mathrm{ATE}}$ requires extensions of Assumptions~\ref{ass1}--\ref{ass4} to $T$ phases. 
Assumption~\ref{ass1} is unchanged: Phase 1 assignment is randomized within each site. 
Assumption~\ref{ass2} imposes three sets of within-site zero covariance conditions. First, in each outcome model, the individual-specific coefficient $\pi^{Y_t}_{C_t ik}$ on each treatment term $\prod_{c \in C_t} D_c$, including terms that involve the Phase 1 treatment, is uncorrelated with the individual-specific ITT effect of Phase 1 assignment on that term. 
Second, each carry-over coefficient $\theta^{Y_t}_{jik}$ is uncorrelated with the individual-specific ITT effect on the corresponding earlier outcome $Y_j$, for $j=1,\ldots,t-1$. Third, each carry-over coefficient $\theta^{Y_t}_{jik}$ is uncorrelated with the individual-specific cumulative treatment effect on $Y_j$. 
Assumption~\ref{ass3} extends the between-site independence conditions to all phases. In the site-level model for the ITT effect on each outcome $Y_t$, every site-specific treatment coefficient $\pi^{Y_t}_{C_t k}$ and carry-over coefficient $\theta^{Y_t}_{jk}$ is independent of the full vector of site-specific ITT effects and take-up rates that appear as predictors in that model. In addition, each carry-over coefficient $\theta^{Y_t}_{jk}$ is independent of the site-specific cumulative ATE on the corresponding earlier outcome, $\delta^{\mathrm{ATE}}_{jk}$. 

Under Assumptions \ref{ass1}–\ref{ass3}, the site-level population model for the ITT effect of Phase 1 assignment on \(Y_t\) is
\begin{equation}\label{eq:site-ITTmodel}
\mathrm{ITT}^{Y_t}_k
=\mathbf z_{tk}^{\top}\boldsymbol\eta_t+\epsilon^{Y_t}_k,
\qquad t=2,\ldots,T.
\end{equation}
Here, \(\mathbf z_{tk}\) collects the constant \(1\), the ITT effects and take-up rates of all nonempty products of treatments in Phases \(2,\ldots,t\), and the ITT effects on earlier outcomes \(Y_1,\ldots,Y_{t-1}\). The vector \(\boldsymbol\eta_t\) contains the corresponding population mean coefficients in the same order. Under Assumption \ref{ass3}, the residual \(\epsilon^{Y_t}_k\) has mean zero and is uncorrelated with the predictors. For each \(t\), Assumption \ref{ass4} requires the predictors in \(\mathbf z_{tk}\), excluding the intercept, to have a finite, positive-definite covariance matrix across sites, ensuring that \(\boldsymbol\eta_t\) is uniquely identified.

As in Equations (\ref{eq3}) and (\ref{eq4}), the cumulative ATE through Phase \(t\) is
\begin{equation}\label{eq:delta_t-ate}
\delta_t^{\mathrm{ATE}}=A_t+B_t,
\qquad t=2,\ldots,T, 
\end{equation}
where
\[
A_t=
\sum_{\substack{C_t\subseteq\{1,\ldots,t\}\\C_t\ne\emptyset}}
\pi^{Y_t}_{C_t}
\qquad\text{and}\qquad
B_t=\sum_{j=1}^{t-1}\theta^{Y_t}_{j}\,\delta_j^{\mathrm{ATE}}.
\]
Here \(A_t\) collects the contributions of all treatment main effects and interactions through Phase \(t\), and \(B_t\) captures the carry-over of earlier cumulative treatment effects through \(Y_1,\ldots,Y_{t-1}\). Starting from \(\delta_1^{\mathrm{ATE}}=\mathrm E(\mathrm{ITT}^{Y_1}_k)\), this recursion yields the cumulative ATE at each successive phase.

Estimation and inference follow the same four-step procedure as in the three-phase case. We estimate the relevant ITT effects and take-up rates within each site, fit the site-level model~\eqref{eq:site-ITTmodel} for $\mathrm{ITT}^{Y_t}_k$ for each \(t=2,\ldots,T\) with LASSO selection of interaction terms, and apply the recursion~\eqref{eq:delta_t-ate}, with the coefficients replaced by their estimates, to obtain \(\hat\delta_T^{\mathrm{ATE}}\). The main additional challenge is dimensionality: the site-level model for the ITT effect on $Y_t$ has $2^t + t - 2$ coefficients, $2^t - t - 1$ of which are interaction coefficients, so the number of coefficients grows rapidly with $t$. We return to this issue in the Discussion section. 

\section{Extension to Noncompliance in Phase 1}

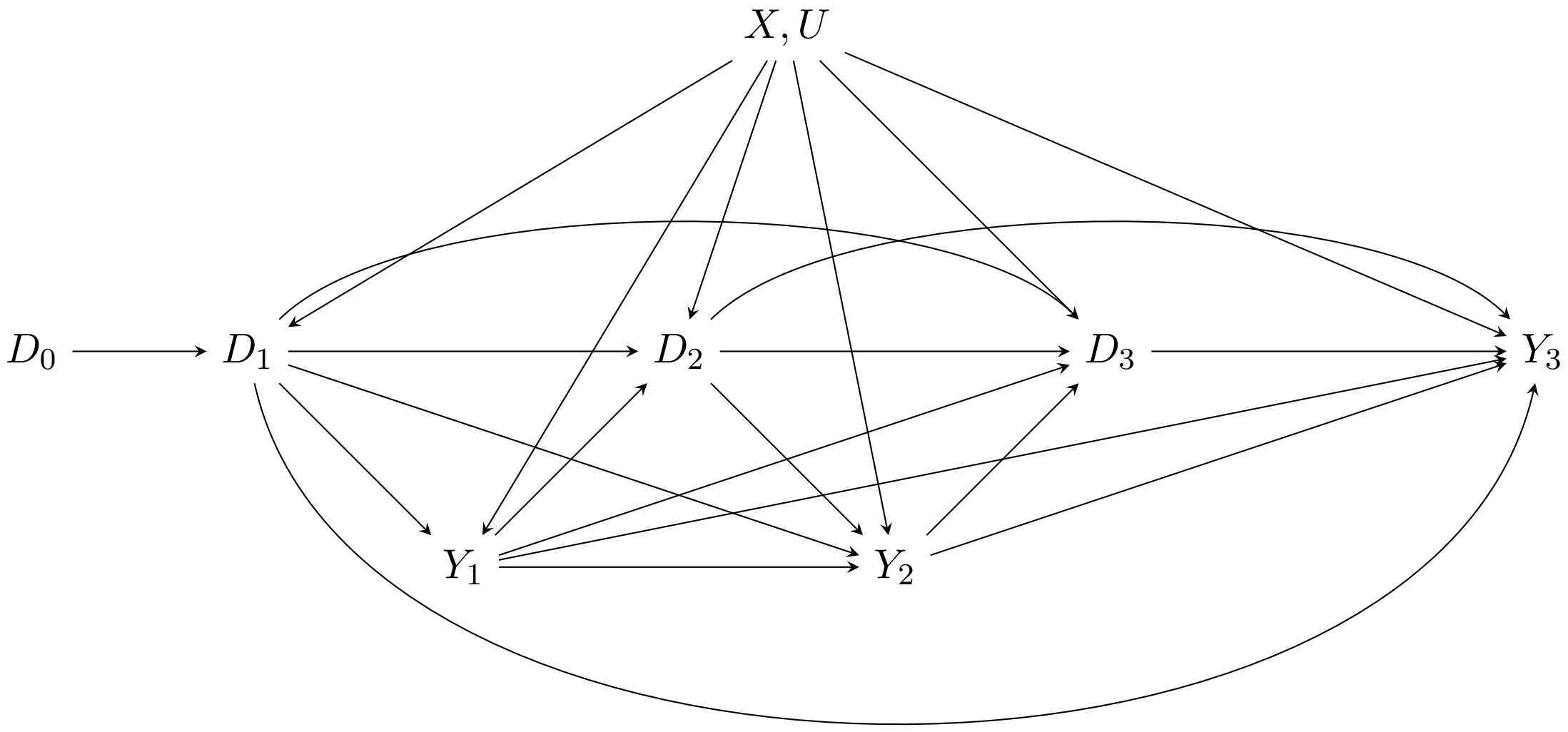
\begin{figure}[t]
\centering
\begin{tikzpicture}[>=stealth]
  \node (D0) at (-2,0) {$D_0$};
  \node (D1)  at (0,0) {$D_1$};
  \node (D2) at (4,0) {$D_2$};
  \node (D3) at (8,0) {$D_3$};
  \node (Y3)  at (12,0) {$Y_3$};
  \node (Y1) at (2,-2) {$Y_1$};
  \node (Y2) at (6,-2) {$Y_2$};
  \node (XU) at (5,3) {$X,U$};

  \draw[->] (D0) -- (D1);

  \draw[->] (D1) -- (D2);
  \draw[->] (D1) -- (Y1);
  \draw[->] (D1) -- (Y2);
  \draw[->] (D1) .. controls (1,-4.5) and (11,-4.5) .. (Y3);
  \draw[->] (D1) .. controls (1.5,1.5) and (6.5,1.5) .. (D3);

  \draw[->] (Y1) -- (Y2);
  \draw[->] (Y1) -- (D2);
  \draw[->] (Y1) -- (D3);
  \draw[->] (D2) -- (D3);
  \draw[->] (D2) -- (Y2);
  \draw[->] (Y2) -- (D3);

  \draw[->] (Y1) -- (Y3);
  \draw[->] (Y2) -- (Y3);
  \draw[->] (D3) -- (Y3);
  \draw[->] (D2) .. controls (5.5,1.5) and (10.5,1.5) .. (Y3);
  
  \draw[->] (XU) -- (D1);
  \draw[->] (XU) -- (D2);
  \draw[->] (XU) -- (D3);
  \draw[->] (XU) -- (Y1);
  \draw[->] (XU) -- (Y2);
  \draw[->] (XU) -- (Y3);

\end{tikzpicture}
\caption{Directed acyclic graph for a three-phase treatment sequence with
noncompliance in Phase 1. Here, $D_0$ denotes the randomized Phase 1
assignment, $D_1$, $D_2$, and $D_3$ denote treatment received in the three
phases, and $Y_1$, $Y_2$, and $Y_3$ denote the corresponding outcomes.
Relative to Figure~\ref{fig1}, the only additions are $D_0$ and the arrows
$D_0\to D_1$ and $(X, U) \to D_1$. Subscripts are suppressed.}
\label{fig:phaseI-noncompliance}
\end{figure}

To focus on posttreatment noncompliance in multi-phase interventions, we have considered the case of full compliance in Phase 1 followed by possible noncompliance in later phases. Our strategy extends readily to settings in which noncompliance may also occur during Phase 1. In this case, we
denote the initial random assignment by $D_0$ and retain $D_t$ and $Y_t$
for treatment received and the outcome in Phase $t$, respectively,
for $t=1,\ldots,T$. Figure~\ref{fig:phaseI-noncompliance} illustrates
the three-phase case by adding $D_0$ and the arrows $D_0\to D_1$ and $(X, U) \to D_1$ to
Figure~\ref{fig1}.

Because participants are not exposed to the treatment until they take it up in Phase 1, it is often reasonable to assume that $D_0$ affects later outcomes only through $D_1$. This exclusion restriction concerns the initial assignment; treatments received may still affect later outcomes directly and through earlier outcomes. Under this restriction, the potential outcome models contain no terms involving
$d_0$. For $t = 1, \ldots, T$,
\begin{equation}
\begin{aligned}
Y_{tik}(d_0,d_1,\ldots,d_t)
&=Y_{tik}(d_1,\ldots,d_t)\\
&=\pi^{Y_t}_{0ik}
+\sum_{\substack{C_t\subseteq\{1,\ldots,t\}\\C_t\neq\emptyset}}
\pi^{Y_t}_{C_tik}\prod_{c\in C_t}d_c
+\sum_{j=1}^{t-1}\theta^{Y_t}_{jik}
Y_{jik}(d_1,\ldots,d_j).
\end{aligned}
\label{eq:model-phaseI-noncompliance}
\end{equation}
The carry-over sum is empty when $t=1$.

For each nonempty subset $C_t\subseteq\{1,\ldots,t\}$, let
$R_{C_t,ik}=\prod_{c\in C_t}D_{cik}$. Throughout this section, all ITT
effects refer to the effects of the initial assignment $D_0$. Thus, for an outcome or
treatment product $R$,
$\mathrm{ITT}^{R}_k
=\mathrm{E}(R_{ik}\mid D_{0ik}=1,S_i=k)
-\mathrm{E}(R_{ik}\mid D_{0ik}=0,S_i=k)$.
Identification requires analogous versions of
Assumptions~\ref{ass1}--\ref{ass4}, with randomization defined for $D_0$
and the within-site zero covariance conditions extended to all treatment
products, including those involving $D_1$. The between-site independence
conditions apply to the resulting ITT predictors and earlier cumulative
ATEs.

For each outcome $Y_t$, $t=1,\ldots,T$, the site-level population model is
\begin{equation}
\mathrm{ITT}^{Y_t}_k
=\sum_{\substack{C_t\subseteq\{1,\ldots,t\}\\C_t\neq\emptyset}}
\pi^{Y_t}_{C_t}\,\mathrm{ITT}^{R_{C_t}}_k
+\sum_{j=1}^{t-1}\theta^{Y_t}_{j}\,\mathrm{ITT}^{Y_j}_k
+\epsilon^{Y_t}_k.
\label{eq:site-ITTmodel-phaseI-noncompliance}
\end{equation}
For $t=1$, the model
reduces to
$\mathrm{ITT}^{Y_1}_k
=\pi^{Y_1}_{1}\,\mathrm{ITT}^{D_1}_k+\epsilon^{Y_1}_k$. A key distinction between~\eqref{eq:site-ITTmodel} and~\eqref{eq:site-ITTmodel-phaseI-noncompliance} is that the first summation in~\eqref{eq:site-ITTmodel-phaseI-noncompliance} includes only the ITT effects of $D_0$ on the later treatments and does not include take-up rates. This is because, under the exclusion restriction, $D_0$ does not have interactions with any other treatments. Each coefficient is the population mean of the corresponding site-specific
coefficient across sites. Under the extended between-site independence
conditions, $\epsilon^{Y_t}_k$ has mean zero and is uncorrelated with the
predictors. 
An analogous rank condition to Assumption~\ref{ass4}, requiring a finite,
nonsingular second-moment matrix of the predictor vector, ensures unique
identification of the population coefficients. 

The cumulative ATE through Phase $t$ compares sustained treatment receipt
with sustained control. Using the same $A_t$ and $B_t$ decomposition,
\[
\delta_t^{\mathrm{ATE}}=A_t+B_t,
\qquad t=2,\ldots,T,
\]
where
\[
A_t=
\sum_{\substack{C_t\subseteq\{1,\ldots,t\}\\C_t\neq\emptyset}}
\pi^{Y_t}_{C_t}
\qquad\text{and}\qquad
B_t=
\sum_{j=1}^{t-1}\theta^{Y_t}_j\,\delta_j^{\mathrm{ATE}}.
\]
The cumulative ATE of the \(T\)-phase intervention is \(\delta_T^{\mathrm{ATE}}\). 
Unlike~\eqref{eq:delta_t-ate}, here $\pi^{Y_t}_{C_t}$ are obtained by using $D_0$ as an instrumental variable within each site before averaging over the sites.

\section{Simulations} %
\label{sim:main}

\subsection{Simulation Design}

Through Monte Carlo simulations, we evaluate the finite-sample performance of MSMT-IV relative to the existing methods in estimating the cumulative ATE of a three-phase intervention. We further investigate whether adjustment for baseline covariates in Step 1 and the LASSO selection of high-order treatment interactions in Step 2 improve estimation. 

The data-generating models in the simulation are consistent with our theoretical models \eqref{eq1} and \eqref{eq2} and reflect key features of Project STAR, a multisite, multi-phase intervention with noncompliance. The Phase 1 treatment, $D_1$, is randomly assigned within sites. Treatment receipt in Phases 2 and 3, $D_2$ and $D_3$, depends on not just Phase 1 assignment but also observed and unobserved baseline characteristics $X$ and $U$, earlier outcomes, and site-specific factors, and is highly persistent from Phase 2 to Phase 3. The outcome models allow treatment effects to vary across sites and include interactions among treatment phases as well as carry-over effects of earlier outcomes.

The estimand of interest is the three-phase cumulative ATE, $\delta_3^{\mathrm{ATE}}$, whose true value is set to be $18.4$. We generate 5,000 independent data sets for each of the six combinations of the number of sites, $K\in\{25,100\}$, and the number of individuals per site, which does not vary across the sites, $n_k\in\{100,1{,}000,5{,}000\}$. Varying $K$ and $n_k$ separately allows us to distinguish the effect of the information available for the site-level analysis in Step 2 from that of the precision of the within-site estimates in Step 1. Section~S4 of the supplementary material provides the data generation details.

\subsection{Methods for Comparison and Evaluation Criteria}

We compare six estimators. The first three are existing approaches. Let $D_{123}=1$ if $D_1 D_2 D_3 = 1$, indicating that an individual receives the experimental condition in all three phases; let $D_{123}=0$ if $(1-D_1) (1-D_2) (1-D_3) = 1$, indicating that an individual receives the control condition in all three phases; $D_{123}$ is missing for individuals who do not comply with the Phase 1 assignment in Phase 2 or 3. The naive estimator (Naive) regresses $Y_3$ on $D_{123}$ within each site and then aggregates the site-specific estimates across the $K$ sites. Its covariate-adjusted version (Naive-adj) additionally adjusts for the site-mean-centered observed baseline covariates $X$. The Naive estimator does not remove any confounding; Naive-adj removes some confounding associated with $X$ and is expected to improve precision. Inverse-probability-of-treatment weighting (IPTW) uses weights to adjust for the observed baseline covariates $X$ and the intermediate outcomes $Y_1$ and $Y_2$. However, it cannot adjust for the unobserved baseline covariates $U$, which affect both treatment receipt in later phases and the outcomes. The remaining three estimators are MSMT-IV, MSMT-IV with covariate adjustment in Step 1 (MSMT-IV-adj), and MSMT-IV-adj with LASSO selection of treatment interactions in Step 2 (MSMT-IV-adj-LASSO). 

We evaluate the point estimators by their bias, empirical variance, and mean squared error (MSE) across the 5,000 replications. Bias is the mean of the estimates minus the true value of $\delta_3^{\mathrm{ATE}}$. The empirical variance is the variance of the estimates across replications and measures their precision. The MSE equals the squared bias plus the empirical variance and measures overall accuracy. For confidence intervals constructed by different methods, we evaluate the coverage rates of nominal $95\%$ confidence intervals across 1,000 replications.

\subsection{Simulation Results}

Table~\ref{tbl:estimation_performance} reports the results. The Naive, Naive-adj, and IPTW estimators are substantially biased in all six simulation conditions. Neither increasing the number of sites nor increasing the sample size per site removes this bias. By contrast, the three MSMT-IV estimators have much smaller bias, which generally decreases as the sample size per site increases. Increasing the number of sites alone does not consistently reduce the bias of any estimator. Baseline covariate adjustment (Naive-adj vs.\ Naive and MSMT-IV-adj vs.\ MSMT-IV) reduces the empirical variance in every condition and does not increase bias. The MSMT-IV estimators are less precise than the benchmarks, but their reduction in bias more than offsets their larger variance. Each MSMT-IV estimator has a lower MSE than every benchmark in all six conditions. The advantage grows as either the number of sites or the sample size per site increases.

LASSO selection further reduces bias and improves precision, and MSMT-IV-adj-LASSO has the lowest MSE of all six estimators in every condition. Relative to MSMT-IV-adj, it reduces the MSE by approximately $16\%$ to $27\%$ with 25 sites and by $10\%$ to $14\%$ with 100 sites.
The larger gains with fewer sites are consistent with the motivation for using the LASSO: when there are few site-level observations relative to the number of coefficients, the OLS fit of the full site-level regression is least stable, so removing weakly supported interaction terms helps most. 

\begin{table}[!htbp]
\centering
\begin{threeparttable}
\caption{Bias, Empirical Variance, and Mean Squared Error of Six Estimators of the Cumulative Three-Phase ATE}
\label{tbl:estimation_performance}
\small
\setlength{\tabcolsep}{5pt}
\begin{tabular}{@{}lrrrrrr@{}}
\toprule
& \multicolumn{3}{c}{$K=25$} & \multicolumn{3}{c}{$K=100$} \\
\cmidrule(lr){2-4}\cmidrule(lr){5-7}
Estimator & $100$ & $1{,}000$ & $5{,}000$ & $100$ & $1{,}000$ & $5{,}000$ \\
\midrule
\multicolumn{7}{@{}l}{\textit{Bias}} \\
Naive             & 3.78 & 3.76 & 3.79 & 3.80 & 3.77 & 3.77 \\
Naive-adj         & 2.90 & 2.89 & 2.91 & 2.92 & 2.90 & 2.90 \\
IPTW              & 3.24 & 3.21 & 3.20 & 3.24 & 3.20 & 3.19 \\
MSMT-IV           & 0.32 & 0.19 & 0.07 & 0.31 & 0.22 & 0.06 \\
MSMT-IV-adj       & 0.23 & 0.14 & 0.05 & 0.23 & 0.16 & 0.04 \\
MSMT-IV-adj-LASSO & 0.11 & 0.11 & 0.00 & 0.12 & 0.11 & 0.00 \\
\addlinespace
\multicolumn{7}{@{}l}{\textit{Empirical variance}} \\
Naive             & 2.52 & 0.98 & 0.82 & 0.63 & 0.24 & 0.20 \\
Naive-adj         & 2.06 & 0.70 & 0.56 & 0.52 & 0.17 & 0.14 \\
IPTW              & 1.96 & 0.65 & 0.53 & 0.48 & 0.16 & 0.13 \\
MSMT-IV           & 8.60 & 4.31 & 3.45 & 1.69 & 0.80 & 0.57 \\
MSMT-IV-adj       & 7.73 & 3.93 & 3.35 & 1.50 & 0.74 & 0.55 \\
MSMT-IV-adj-LASSO & 6.54 & 3.00 & 2.43 & 1.38 & 0.64 & 0.48 \\
\addlinespace
\multicolumn{7}{@{}l}{\textit{MSE}} \\
Naive             & 16.81 & 15.11 & 15.15 & 15.08 & 14.48 & 14.42 \\
Naive-adj         & 10.46 & 9.04 & 9.04 & 9.02 & 8.59 & 8.53 \\
IPTW              & 12.44 & 10.97 & 10.80 & 11.00 & 10.41 & 10.33 \\
MSMT-IV           & 8.71 & 4.35 & 3.46 & 1.79 & 0.85 & 0.58 \\
MSMT-IV-adj       & 7.78 & 3.95 & 3.35 & 1.55 & 0.77 & 0.56 \\
MSMT-IV-adj-LASSO & 6.56 & 3.01 & 2.43 & 1.39 & 0.66 & 0.48 \\
\bottomrule
\end{tabular}
\begin{tablenotes}[flushleft]
\footnotesize
\item \textit{Note.} Column headings give $n_k$, the number of individuals per site, and $K$ is the number of sites. The true value of $\delta_3^{\mathrm{ATE}}$ is $18.4$. Results are based on 5,000 Monte Carlo replications per condition. The suffix ``adj'' denotes regression adjustment for observed baseline covariates. LASSO denotes selection of treatment interactions followed by an OLS refit.
\end{tablenotes}
\end{threeparttable}
\end{table}

For different ways of constructing confidence intervals, we compare the coverage rates of nominal $95\%$ confidence intervals for the three-phase cumulative ATE estimated by the covariate-adjusted MSMT-IV estimator. The full comparison of 10 alternative methods is in Section~S5 of the supplementary material. Here we focus on the improper normal-approximation interval, which does not account for Step~1 estimation uncertainty, and the site-level jackknife intervals \citep{mackinnon2023fast} which have the best performance across all compared methods. Table~\ref{tbl:inference_performance} reports the coverage rates over 1,000 Monte Carlo replications per scenario. To allow for Monte Carlo uncertainty when selecting a method, we use $93.65\%$--$96.35\%$ as the reference range for simulated coverage rates when the true coverage is $95\%$ \citep{morris2019using}.

In the scenario resembling the application data in size ($K=75$, $n_k=50$), the improper interval and the site-level jackknife $t$ interval both have $95.4\%$ coverage, and the site-level jackknife $z$ interval has $94.9\%$ coverage, all within the reference range. The improper interval shows under-coverage in the other four scenarios and falls below the reference range in both scenarios with $n_k=1{,}000$. These results illustrate the consequence of ignoring the uncertainty in the Step~1 estimates in a two-step estimation. Both site-level jackknife intervals are within the reference range in the same four of the five scenarios. When $K=25$ and $n_k=100$, both exceed the upper bound, with coverage rates of $96.7\%$ and $97.7\%$ for the $z$ and $t$ intervals, respectively. Given the limited number of scenarios examined and the close performance of the two methods, we do not have sufficient evidence to favor one over the other.

\begin{table}[!htbp]
\centering
\begin{threeparttable}
\caption{Coverage rates (\%) of nominal $95\%$ confidence intervals
for the three-phase cumulative ATE}
\label{tbl:inference_performance}
\small
\setlength{\tabcolsep}{6pt}
\begin{tabular}{@{}lrrrrr@{}}
\toprule
& $K=75$ & \multicolumn{2}{c}{$K=25$}
         & \multicolumn{2}{c}{$K=100$} \\
\cmidrule(lr){2-2}\cmidrule(lr){3-4}\cmidrule(lr){5-6}
Method & $50$ & $100$ & $1{,}000$ & $100$ & $1{,}000$ \\
\midrule
Improper normal approximation & 95.4 & 94.4 & 92.7 & 94.1 & 93.1 \\
Site-level jackknife ($z$)    & 94.9 & 96.7 & 95.8 & 94.5 & 94.6 \\
Site-level jackknife ($t$)    & 95.4 & 97.7 & 96.3 & 94.8 & 94.9 \\
\bottomrule
\end{tabular}
\begin{tablenotes}[flushleft]
\footnotesize
\item \textit{Note.} $K$ is the number of sites. Column headings give $n_k$, 
the number of individuals per site. The first scenario
approximates the application design. The $z$ and $t$ intervals use
standard normal and $t_{K-1}$ critical values, respectively.
\end{tablenotes}
\end{threeparttable}
\end{table}

\section{Application to Project STAR} %

\subsection{Research Design}

We illustrate the MSMT-IV method with an evaluation of the impact of class size reduction in early elementary grades on student learning. 
The kindergarten sample in Project STAR consisted of 6,325 students across 79 participating schools. 
At the beginning of the kindergarten year, students were randomly assigned within each school to either small classes (the experimental condition) or regular classes (the control condition). 
Primarily due to family relocation, 1,810 kindergartners left Project STAR after one year, while 2,313 new students enrolled in the participating schools. 
Among students who left the study after kindergarten, those who had attended small classes did not differ from those who had attended regular classes in observed pretreatment characteristics. 
Students who were newly enrolled in Grade 1 or Grade 2 were randomly assigned to either small or regular classes. 
At the beginning of each school year, teachers within each school were also randomly assigned to the classes.

\subsection{Patterns of Noncompliance}

The outcome of interest is a student's sum of reading and math test scores on the Stanford Achievement Test by the end of Grade 2. Our causal estimand is the cumulative ATE of attending a small class versus a regular class over three consecutive years. 
The target population for this study is represented by the 3,547 students who were enrolled in the 75 Project STAR schools from kindergarten through Grade 2. 
However, noncompliance started to occur after the kindergarten year: 99 students switched from a small class to a regular class, while 288 students switched from a regular class to a small class in either Grade 1 or 2. 
The noncompliance rate was about $9\%$ in the experimental group and $12\%$ in the control group. 
The first two columns of Table~\ref{tab:application_descriptives} list the eight possible treatment sequences and the number of students with each. 
Notably, most students who switched class types did not return to their originally assigned class type.

\begin{table}[htbp]
\centering
\begin{threeparttable}
\caption{Descriptive statistics by treatment sequence}
\label{tab:application_descriptives}
\small
\setlength{\tabcolsep}{3pt}
\renewcommand{\arraystretch}{1.12}
\begin{tabular}{@{}cr*{3}{rrr}@{}}
\toprule
 & & \multicolumn{3}{c}{$Y_1$ (K)} & \multicolumn{3}{c}{$Y_2$ (G1)} & \multicolumn{3}{c}{$Y_3$ (G2)} \\
\cmidrule(lr){3-5}\cmidrule(lr){6-8}\cmidrule(lr){9-11}
$(D_1,D_2,D_3)$ & Frequency & $n$ & Mean & SD & $n$ & Mean & SD & $n$ & Mean & SD \\
\midrule
$(0,0,0)$ & 2,134 & 1,997 & 935.3 & 68.6 & 2,060 & 1,070.4 & 84.6 & 2,039 & 1,178.6 & 82.3 \\
$(0,0,1)$ & 93 & 90 & 942.9 & 68.8 & 87 & 1,067.3 & 88.6 & 85 & 1,185.1 & 93.2 \\
$(0,1,0)$ & 8 & 7 & 899.7 & 108.6 & 8 & 1,057.4 & 136.1 & 8 & 1,124.1 & 96.9 \\
$(0,1,1)$ & 187 & 173 & 929.8 & 74.1 & 178 & 1,072.1 & 80.1 & 175 & 1,174.7 & 84.0 \\
$(1,0,0)$ & 55 & 50 & 933.1 & 52.1 & 51 & 1,083.8 & 87.5 & 51 & 1,189.3 & 90.9 \\
$(1,0,1)$ & 17 & 17 & 917.5 & 40.2 & 17 & 1,046.6 & 49.4 & 16 & 1,143.8 & 64.7 \\
$(1,1,0)$ & 27 & 23 & 936.6 & 77.6 & 26 & 1,085.3 & 94.5 & 25 & 1,153.4 & 71.9 \\
$(1,1,1)$ & 1,026 & 961 & 949.6 & 71.5 & 991 & 1,089.1 & 89.2 & 969 & 1,191.6 & 85.4 \\
\midrule
All students & 3,547 & 3,318 & 939.2 & 69.9 & 3,418 & 1,076.0 & 86.3 & 3,368 & 1,182.0 & 83.9 \\
\bottomrule
\end{tabular}
\begin{tablenotes}[flushleft]
\footnotesize
\item \textit{Note.} Statistics pool students across schools, weighting each student equally.
$D_1$, $D_2$, and $D_3$ indicate attendance in a small class (1) rather than a regular class (0) in kindergarten (K), Grade~1 (G1), and Grade~2 (G2), respectively.
$Y_1$, $Y_2$, and $Y_3$ are the sums of reading and math scores in the corresponding grades.
Frequency is the number of students with each treatment sequence; $n$ is the number of students with an observed value of each outcome.
Means and standard deviations (SDs) of each outcome are based on all observed values, without imputation of missing data.
\end{tablenotes}
\end{threeparttable}
\end{table}

\citet{Krueger1999} suggested that the moves between class types were likely due to students' behavioral problems or parental complaints.
We reason that how a student fared under the earlier treatments is at least partly reflected in the combined reading and math test scores at the end of kindergarten ($Y_1$) and Grade~1 ($Y_2$). These scores may in turn predict both the student's later treatment receipt and later outcomes. 
As shown in the rightmost section of Table~\ref{tab:application_descriptives}, students who attended small classes in all three years, $(1,1,1)$, scored 13 points higher on average in Grade~2 than those who attended regular classes in all three years, $(0,0,0)$. 
However, in both the $D_1=1$ and $D_1=0$ groups, students with lower early scores were more likely to switch class types after Phase 1.
Among students initially assigned to small classes, those who switched to regular classes in Grade~1, $(1,0,0)$ and $(1,0,1)$, had considerably lower average kindergarten scores, measured before the switch, than those who remained in small classes through Grade~2, $(1,1,1)$. 
Similarly, students who switched to regular classes in Grade~2, $(1,1,0)$, had lower kindergarten and Grade~1 scores than the $(1,1,1)$ group, with both scores measured before the switch.
A similar pattern appears among students initially assigned to regular classes. Those who switched to small classes in Grade~1, $(0,1,1)$ and $(0,1,0)$, or in Grade~2, $(0,0,1)$, tended to have lower scores before the switch than those who remained in regular classes through Grade~2, $(0,0,0)$.

\subsection{Patterns of Missing Data}
The observed pretreatment covariates ($X$) include student gender, race, age at kindergarten entry, free-lunch status, kindergarten repetition status, and special education status in kindergarten. Missingness in these covariates is minimal. In contrast, treatment data are missing for 28.6\% of students in Grade~1 and 42.1\% in Grade~2. Nonrandom attrition may limit external validity, while differential attrition across treatment groups may compromise within-site randomization among the retained students. As discussed in Section~S6 of the supplementary material, our analysis reveals no clear evidence that pretreatment covariates predict attrition differently across the two kindergarten assignment groups, although differential attrition cannot be completely ruled out.

Because the students with missing treatment data are those who left the study, our main analysis uses the 3,547 students with complete treatment data in all three years. Among these students, the missing rates are $6.46\%$ for $Y_1$, $3.64\%$ for $Y_2$, and $5.05\%$ for $Y_3$. We multiply impute missing outcome and covariate values using the \texttt{mice} package in R \citep{vanBuuren2011}, generating 10 imputed data sets. The imputation model includes school indicators, pretreatment covariates, and treatments and outcomes in all three years.

\subsection{Analytic Procedures}

We apply the MSMT-IV strategy to each imputed dataset, following the steps described in the Estimation and Inference Section. In step 1, through a school-by-school analysis, we obtain OLS estimates of the school-specific ITT effects of kindergarten assignment on later treatments and outcomes. We also obtain OLS estimates of the school-specific take-up rates of attending small classes in Grade~1, Grade~2, or both, among students initially assigned to small classes in kindergarten. To increase estimation efficiency and reduce bias, we adjust for the individual-level pretreatment covariates $X$ each centered at its school mean. 

In Step 2-1, we fit the school-level model~\eqref{eq5}. The response variable is the estimated school-specific ITT effect on the Grade~1 outcome, and the predictors are the estimated ITT effects on the kindergarten outcome and on Grade~1 treatment receipt, together with the estimated take-up rate of small classes in Grade~1 among students assigned to small classes in kindergarten. In Step 2-2, we fit model~\eqref{eq6}, in which the response variable is the estimated school-specific ITT effect on the Grade~2 outcome. The predictors are the estimated ITT effects on the kindergarten and Grade~1 outcomes, on Grade~1 and Grade~2 treatment receipt, and on receipt of small classes in both Grade~1 and Grade~2, together with the estimated take-up rates of small classes in Grade~1, in Grade~2, and in both grades. We use the LASSO to select which of the four interaction terms to retain.

In Step 3, we compute point estimates of the ATE of attending a small class in kindergarten on the kindergarten outcome, the cumulative ATE of attending small classes in kindergarten and Grade~1 on the Grade-1 outcome, as specified in \eqref{eq3}, and the cumulative ATE of attending small classes from kindergarten through Grade~2 on the Grade-2 outcome, as specified in \eqref{eq4}.

In Step~4, we apply the school-level jackknife procedure described in the estimation and inference section to each of the $M=10$ imputed datasets. In each data set, we compute the jackknife variance by omitting one school at a time. For the analysis with LASSO, we retune the penalty after each jackknife deletion by leave-one-school-out cross-validation on the remaining schools, and refit the LASSO-selected model to these schools by OLS. We then combine the 10 sets of cumulative ATE estimates and jackknife variances using Rubin's rules \citep{rubin1987multiple}. The pooled estimate, $\bar{\delta}^{\text{ATE}}$, is the average of the 10 estimates. The estimated variance is $V=\bar{U}_\text{J}+(1+1/M)B$, where $\bar{U}_\text{J}$ is the average of the 10 within-imputation jackknife variances and $B$ is the between-imputation variance of the 10 estimates. 
When constructing confidence intervals, let $\phi=(1+1/M)B/V$ denote the between-imputation proportion of the estimated variance. For the site-level jackknife with standard normal critical value ($z$ method), we use the formula proposed by \citet{rubin1987multiple} to obtain the degrees of freedom after multiple imputation
\[
\nu_{\mathrm{R}}=\frac{M-1}{\phi^2}.
\]
For the site-level jackknife with $t$ critical value ($t$ method), we use the small-sample adjustment proposed by \citet{barnard1999small}. Let $K-1$ denote the complete-data degrees of freedom, where $K$ is the number of schools. We obtain the adjusted degrees of freedom
\[
\nu_{\mathrm{BR}}=\left\{\frac{\phi^2}{M-1}+
\frac{K+2}{K(K-1)(1-\phi)}\right\}^{-1}.
\]
For both methods, we construct the approximate $95\%$ confidence interval as $\bar{\delta}^{\text{ATE}}\pm t_{\nu,0.975}\sqrt{V}$, where $\nu=\nu_{\mathrm{R}}$ for the $z$ method and $\nu=\nu_{\mathrm{BR}}$ for the $t$ method.

\subsection{Analysis Results}
Pooling the MSMT-IV results across the 10 imputed data sets, we estimate that attending a small class rather than a regular class from kindergarten through Grade~2 increases the combined Grade~2 reading and math scores by 10.69 points. Scaled by the pooled within-school standard deviation of the Grade~2 outcome among students initially assigned to regular classes, this corresponds to an effect size of about 0.14. Using site-level jackknife variances combined across imputations with Rubin's rules, the $95\%$ confidence interval is $(-3.31, 24.68)$ points, or $(-0.045, 0.333)$ in terms of effect size. With LASSO selection of interaction terms, the estimated cumulative ATE is 8.43 points, corresponding to an effect size of 0.11, with a $95\%$ confidence interval of $(-5.40, 22.27)$ points, or $(-0.073, 0.301)$ in terms of effect size. Both estimates are positive, but neither is statistically significant at the $5\%$ level.

For comparison, attending small classes in both kindergarten and Grade~1 is estimated to increase the combined Grade~1 reading and math scores by 16.77 points, corresponding to an effect size of 0.23. The $95\%$ confidence interval is $(0.66, 32.87)$ points, or $(0.009, 0.457)$ in terms of effect size. The results suggest a statistically significant benefit of attending small classes in both kindergarten and Grade~1. Given the relatively wide confidence intervals, we cannot conclude that the cumulative benefit of experiencing three years of class size reduction is less than that of two years. Nonetheless, one possibility is that some schools eventually provided compensatory resources to students in regular-size classes, which may have attenuated the impact of class size reduction.

\subsection{Evaluation of Identification Assumptions}

\textbf{\textit{Assumption~\ref{ass1}. Within-site ignorable Phase 1 treatment assignment.}}
Randomization of kindergarten class assignment guarantees Assumption~\ref{ass1} in the absence of differential attrition within schools. We find no evidence that the observed pretreatment covariates predict missingness differently in the two kindergarten assignment groups.
In applications where a pretreatment covariate $X$ does predict the missing indicator $M$ differently across assignment groups, an analysis restricted to students with complete treatment data may yield biased estimates of the cumulative ATE. In such cases, the analyst may stratify the sample by $X$, estimate the cumulative ATE within each stratum, and then take a weighted average across strata.

\textbf{\textit{Assumption~\ref{ass2}. Within-site zero covariance.}}
Assumption~\ref{ass2} may be questionable on substantive grounds. For example, if students receiving special education benefit more from small classes and if they are also more likely to switch from regular to small classes, the zero covariance condition would not hold. 
If a covariate in $X$, such as special education status, predicts both the ITT effects on the outcomes and the ITT effects on treatment receipt, one remedy is to stratify students by that covariate, estimate the conditional ITT effects and take-up rates within each stratum in each school, and compute the cumulative ATE as an average of the stratum-specific estimates weighted by the proportion of students in each stratum. Stratification addresses the part of the violation explained by observed covariates. Assumption~\ref{ass2} may also be violated by unmeasured posttreatment confounders, such as behavioral problems that emerge during kindergarten or Grade~1 and are not fully captured in Grade~1 reading and math scores. Developing sensitivity analyses to assess the consequences of such omitted posttreatment confounding is an important direction for future research. The second and third zero covariance conditions required by Assumption~\ref{ass2} are less concerning given that there is no strong evidence in the education literature suggesting differential carry-over effects across demographic groups.

\textbf{\textit{Assumption~\ref{ass3}. Between-site independence.}}
Assumption~\ref{ass3} would be violated, for example, if students in urban schools benefited more from small classes in kindergarten and if the carry-over effect of the kindergarten outcome on the Grade-1 outcome were also greater in urban schools. To check for this possibility, we first examine the bivariate association between urbanicity and the school-specific ITT effects on the kindergarten outcome. If such an association exists, we then examine whether the association between the kindergarten and Grade-1 outcomes, conditional on $D_1$, $D_2$, and their interaction, differs by urbanicity. If the results suggest that urbanicity induces dependence between the school-specific ITT effects on the kindergarten outcome and the carry-over effects, one may stratify schools by urbanicity, estimate the cumulative ATE within each stratum, and then take a weighted average across strata. However, stratification is feasible only if each stratum contains enough schools to estimate the school-level models in Step~2. Assumption~\ref{ass3} may also be violated by unmeasured school-level posttreatment confounders. As with Assumption~\ref{ass2}, developing sensitivity analyses for this possibility is a topic for future research.

\section{Discussion}

The fade-out of the impacts of one-time interventions has been a major concern in intervention research. An antidote is to keep an effective intervention in place over multiple phases, with the goal of producing sustained benefits. Researchers have accordingly designed experiments that randomly assign participants to an experimental or a control condition intended to continue across multiple phases. In the absence of noncompliance, such designs identify the cumulative ATE of a multi-phase intervention. In practice, however, participants often switch conditions after the initial phase especially as the number of phases increases. 

Extending recent methodological developments, this study introduces analytic strategies that address posttreatment noncompliance in evaluating the cumulative ATE of interventions spanning three or more phases. The key idea is to capitalize on multisite randomized trials by using the random assignment of the Phase 1 treatment within each site as an instrumental variable. In Step~1, we estimate the site-specific ITT effects of this assignment on time-varying treatment receipt and outcomes, along with the take-up rates among those assigned to the treatment. In Step~2, we fit site-level regression models that exploit the variation in these quantities across sites to estimate the parameters that make up the cumulative ATEs, using the LASSO to select interaction terms. Combining these estimates through a recursion yields the cumulative ATE, and a site-level jackknife provides confidence intervals. We further extend this framework to multi-phase randomized trials in which noncompliance also occurs in Phase 1, so that some participants never take up the treatment to which they were initially assigned.

The main contribution of the MSMT-IV strategy is that, unlike most existing methods, it adjusts for both observed pretreatment and observed posttreatment confounding while allowing for unobserved pretreatment confounding under the assumptions described above. In contrast, familiar methods such as ANOVA and ANCOVA, whether they include or exclude noncompliers, can remove neither unobserved pretreatment confounding nor observed posttreatment confounding. Growth curve models have similar limitations. Two-way fixed effects models cannot adjust for observed posttreatment confounders or for unobserved pretreatment confounders that moderate the treatment effects. Our strategy also replaces the sequential ignorability assumption required by IPTW with assumptions that allow for unobserved pretreatment confounders of the relationship between later treatments and outcomes. Finally, it relaxes the exclusion restriction required by the conventional IV method by including a direct effect of the Phase 1 treatment on later outcomes and by explicitly modeling the intermediate outcomes as posttreatment confounders.

In all simulated conditions, which involve substantial unobserved pretreatment confounding, the MSMT-IV estimators have much smaller bias and lower MSE than the comparison methods, and LASSO selection of interaction terms further improves precision and reduces MSE without increasing bias beyond Monte Carlo error.

Future research may address the remaining issues listed below. 

\textbf{\textit{Finite Sample Bias.}} The site-specific ITT effects and take-up rates estimated in Step~1 may have correlated estimation errors. When these estimated site-level quantities are entered as predictors and outcomes in Step~2, they may give rise to finite sample bias in the MSMT-IV estimator especially when the sample size per site is relatively small. Possible solutions include moment-based corrections \citep{Fuller1980,Fuller1987} and likelihood-based corrections \citep{AmemiyaFuller1984, Ghidey_2013} that account for the joint covariance of the Step~1 estimation errors. A fully Bayesian analysis of the multilevel data incorporating measurement models provides an alternative solution \citep{Thompson_1997, McIntosh_1996, Arends_2000, Sharp_2000}. These correction methods each have their limitations. Our preliminary investigation reveals that correction with the estimated error covariance can introduce additional bias, and the moment-based estimator can become unstable with small within-site samples. A within-site bootstrap estimate of the error covariance improves bias-correction performance, but the increase in empirical variance outweighs the reduction in bias especially when the sample size per site is relatively small. With larger within-site samples, the original MSMT-IV estimator is already nearly unbiased and the correction offers little benefit. A fully Bayesian approach to the multilevel data provides a natural correction for finite sample bias. Simulation results suggest good performance when we apply the fully Bayesian approach to a two-phase treatment with noncompliance. However, computational time becomes prohibitive for a three-phase treatment.

\textbf{\textit{High Dimensionality.}} As the number of phases increases, the number of parameters increases exponentially, so statistical power declines. In the absence of Phase-1 noncompliance, at Step~2, a three-phase model includes 9 coefficients; a four-phase model includes 18.
Identification requires the population design matrix of the site-level predictors to have full rank, and unrestricted OLS estimation requires enough sites with independent variation in the predictors. The LASSO procedure extends naturally to more phases, selecting treatment interactions while retaining all treatment main effects and earlier-outcome terms. Such selection can improve the stability of estimation but cannot substitute for the variation required for identification; omitting nonzero interactions may also introduce bias. As the number of phases grows, however, theoretical considerations may allow the analyst to simplify the model. Some interaction terms, such as those among three or more phases, may be assumed negligible. Others may be redundant: for example, if participants cannot return to the treatment after leaving it, the outcome models and the site-level models in Step~2 can both be simplified without affecting the estimand.

\textbf{\textit{Functional Form Assumptions.}} Although the theoretical models place no restrictions on how the outcomes depend on the treatment sequence, they impose two functional form assumptions, which can be violated if earlier outcomes are nonlinearly associated with a later outcome or if the carry-over effects depend on the treatments received. Such violations could bias the estimated carry-over coefficients and, through the recursion, the estimated cumulative ATE. To overcome this limitation, future research may explore model specifications that are flexible yet estimable with a modest number of sites.

\textbf{\textit{Sensitivity Analysis.}} The identification assumptions cannot be empirically verified with observed data. Therefore, sensitivity analyses are needed to assess how robust the conclusions are to plausible violations. Since the cumulative ATE is a function of the site-level coefficients, a violation that biases these coefficients translates directly into bias in the cumulative ATE. For example, if individual treatment effects are correlated with individual compliance within sites, in violation of Assumption~\ref{ass2}, the analyst could specify a plausible range for this correlation and examine how the estimated cumulative ATE changes. Similar strategies apply to the between-site independence assumption, differential attrition, and the functional form assumptions. Developing such sensitivity analyses for multi-phase interventions with noncompliance is an important direction for future research.

\vspace{0.5cm}

\bibliographystyle{plainnat}
\bibliography{reference}
\clearpage
\begin{center}
{\Large\bfseries Supplementary Material\par}
\medskip
{\large What If Everyone Fully Complies Throughout: Multisite IV for Identifying the Cumulative ATE\par}
\end{center}
\renewcommand{\theHsection}{supp.\arabic{section}}
\renewcommand{\theHequation}{supp.\arabic{equation}}
\renewcommand{\theHtable}{supp.\arabic{table}}
\renewcommand{\theHfigure}{supp.\arabic{figure}}
\setcounter{page}{1}
\setcounter{equation}{0}
\setcounter{section}{0}
\setcounter{figure}{0}
\setcounter{table}{0}
\renewcommand {\thepage} {S\arabic{page}}
\renewcommand {\theequation} {S\arabic{equation}}
\renewcommand {\thesection} {S\arabic{section}}
\renewcommand{\thefigure}{S\arabic{figure}}
\renewcommand{\thetable}{S\arabic{table}}

Section S1 presents the proof of Theorem 1.

Section S2 presents the derivations of the reduced-form models.

Section S3 describes how the LASSO in Step 2-2 is implemented.

Section S4 outlines the data generation plan for the simulations.

Section S5 provides comparisons between alternative methods for inference.

Section S6 analyzes the patterns of missing outcomes in the application study.

\section{Proof of Theorem 1}

Under models (\ref{eq1}) and (\ref{eq2})
\begin{align}
\delta_3^{\mathrm{ATE}}&=\mathrm{E}\left[\mathrm{E}\left\{Y_{3ik}(1,1,1)-Y_{3ik}(0,0,0)|S_i=k\right\}\right]\nonumber\\&=\mathrm{E}[\mathrm{E}\{(\pi^{Y_3}_{0ik}+\theta^{Y_3}_{1ik}Y_{1ik}(1)+\theta^{Y_3}_{2ik}Y_{2ik}(1,1)+\pi^{Y_3}_{1ik}+\pi^{Y_3}_{2ik}+\pi^{Y_3}_{3ik}\nonumber\\&\qquad+\pi^{Y_3}_{12ik}+\pi^{Y_3}_{13ik}+\pi^{Y_3}_{23ik}+\pi^{Y_3}_{123ik})\nonumber\\&~~~~-(\pi^{Y_3}_{0ik}+\theta^{Y_3}_{1ik}Y_{1ik}(0)+\theta^{Y_3}_{2ik}Y_{2ik}(0,0))|S_i=k\}]\nonumber\\&=\mathrm{E}\{\mathrm{E}(\theta^{Y_3}_{1ik}\delta_{1ik})+\mathrm{E}(\theta^{Y_3}_{2ik}\delta_{2ik})\nonumber\\&~~~~+\pi^{Y_3}_{1k}+\pi^{Y_3}_{2k}+\pi^{Y_3}_{3k}+\pi^{Y_3}_{12k}+\pi^{Y_3}_{13k}+\pi^{Y_3}_{23k}+\pi^{Y_3}_{123k}\}\nonumber\\&=\mathrm{E}[\theta^{Y_3}_{1k}\delta^{\text{ATE}}_{1k}+\theta^{Y_3}_{2k}\delta^{\text{ATE}}_{2k}+\pi^{Y_3}_{1k}+\pi^{Y_3}_{2k}+\pi^{Y_3}_{3k}+\pi^{Y_3}_{12k}+\pi^{Y_3}_{13k}+\pi^{Y_3}_{23k}+\pi^{Y_3}_{123k}]\nonumber\\&=\theta^{Y_3}_{1}\delta^{\text{ATE}}_{1}+\theta^{Y_3}_{2}\delta^{\text{ATE}}_2+\pi^{Y_3}_{1}+\pi^{Y_3}_{2}+\pi^{Y_3}_{3}+\pi^{Y_3}_{12}+\pi^{Y_3}_{13}+\pi^{Y_3}_{23}+\pi^{Y_3}_{123},\nonumber
\end{align}
where the second to last equality holds under Assumption 2 and the last equality holds under Assumption 3.

\section{Derivations of the Reduced-Form Models}
\textit{Reduced-Form Model for $Y_2$.} For each school $k$, following the theoretical model for $Y_{2ik}(d_1,d_2)$, we have that 
$$\mathrm{E}\left\{Y_{2ik}(d_1, D_{2ik}(d_1))\right\}=\mathrm{E}\{\pi^{Y_2}_{0ik}+\pi^{Y_2}_{1ik}d_1+\pi^{Y_2}_{2ik}D_{2ik}(d_1)+\pi^{Y_2}_{12ik}d_1 D_{2ik}(d_1)+\theta^{Y_2}_{1ik}Y_{1ik}(d_1)\}.
$$
That is,
$$\mathrm{E}\left\{Y_{2ik}(1, D_{2ik}(1))\right\}=\mathrm{E}\left\{\pi^{Y_2}_{0ik}+\pi^{Y_2}_{1ik}+\pi^{Y_2}_{2ik}D_{2ik}(1)+\pi^{Y_2}_{12ik}D_{2ik}(1)+\theta^{Y_2}_{1ik}Y_{1ik}(1)\right\},
$$
and 
$$\mathrm{E}\left\{Y_{2ik}(0, D_{2ik}(0))\right\}=\mathrm{E}\{\pi^{Y_2}_{0ik}+\pi^{Y_2}_{2ik}D_{2ik}(0)+\theta^{Y_2}_{1ik}Y_{1ik}(0)\}.$$
Then,
\begin{align*}
\mathrm{ITT}^{Y_2}_{k}&=\mathrm{E}\left\{Y_{2ik}(1, D_{2ik}(1))-Y_{2ik}(0, D_{2ik}(0))\right\}\\&=\mathrm{E}\left\{\pi^{Y_2}_{1ik}+\pi^{Y_2}_{2ik}\{D_{2ik}(1)-D_{2ik}(0)\}+\pi^{Y_2}_{12ik} D_{2ik}(1)+\theta^{Y_2}_{1ik}\{Y_{1ik}(1)-Y_{1ik}(0)\}\right\}\\&=\pi^{Y_2}_{1k}+\pi^{Y_2}_{2k}\mathrm{E}\left\{D_{2ik}(1)-D_{2ik}(0)\right\}+\pi^{Y_2}_{12k} \mathrm{E}\left\{D_{2ik}(1)\right\}+\theta^{Y_2}_{1k}\mathrm{E}\{Y_{1ik}(1)-Y_{1ik}(0)\}\\&=\pi^{Y_2}_{1k}+\pi^{Y_2}_{2k}\mathrm{ITT}^{D_2}_k+\pi^{Y_2}_{12k} \beta^{D_2}_{k}+\theta^{Y_2}_{1k}\mathrm{ITT}^{Y_1}_k.
\end{align*}
The second to last equality holds under Assumption $2$. Under Assumption 1, $\mathrm{ITT}^{Y_2}_k$ is identified by the coefficient of $D_{1ik}$ in the OLS
regression of $Y_{2ik}$ on $D_{1ik}$ within site $k$.

\textit{Reduced-form model for $Y_3$.} For each school $k$, following the theoretical model for $Y_{3ik}(d_1, d_2, d_3)$, we have that
\begin{align*}
&~~~~\mathrm{E}\{Y_{3ik}(d_1, D_{2ik}(d_1),D_{3ik}(d_1,D_{2ik}(d_1)))\}\\&=\mathrm{E}\{\pi^{Y_3}_{0ik}+\theta^{Y_3}_{1ik}Y_{1ik}(d_1)+\theta^{Y_3}_{2ik}Y_{2ik}(d_1,D_{2ik}(d_1))+\pi^{Y_3}_{1ik}d_1+\pi^{Y_3}_{2ik}D_{2ik}(d_1)+\pi^{Y_3}_{3ik}D_{3ik}(d_1,D_{2ik}(d_1))\\&~~~~+\pi^{Y_3}_{12ik}d_1D_{2ik}(d_1)+\pi^{Y_3}_{13ik}d_1D_{3ik}(d_1,D_{2ik}(d_1))+\pi^{Y_3}_{23ik}D_{2ik}(d_1)D_{3ik}(d_1,D_{2ik}(d_1))\\&~~~~+\pi^{Y_3}_{123ik}d_1D_{2ik}(d_1)D_{3ik}(d_1,D_{2ik}(d_1))\}.
\end{align*}
That is,
\begin{align*}
&~~~~\mathrm{E}\{Y_{3ik}(1, D_{2ik}(1),D_{3ik}(1,D_{2ik}(1)))\}\\&=\mathrm{E}\{\pi^{Y_3}_{0ik}+\theta^{Y_3}_{1ik}Y_{1ik}(1)+\theta^{Y_3}_{2ik}Y_{2ik}(1,D_{2ik}(1))+\pi^{Y_3}_{1ik}+\pi^{Y_3}_{2ik}D_{2ik}(1)+\pi^{Y_3}_{3ik}D_{3ik}(1,D_{2ik}(1))\\&~~~~+\pi^{Y_3}_{12ik}D_{2ik}(1)+\pi^{Y_3}_{13ik}D_{3ik}(1,D_{2ik}(1))+\pi^{Y_3}_{23ik}D_{2ik}(1)D_{3ik}(1,D_{2ik}(1))\\&\qquad+\pi^{Y_3}_{123ik}D_{2ik}(1)D_{3ik}(1,D_{2ik}(1))\}
\end{align*}
and
\begin{align*}
&~~~~\mathrm{E}\{Y_{3ik}(0, D_{2ik}(0),D_{3ik}(0,D_{2ik}(0)))\}\\&=\mathrm{E}\{\pi^{Y_3}_{0ik}+\theta^{Y_3}_{1ik}Y_{1ik}(0)+\theta^{Y_3}_{2ik}Y_{2ik}(0,D_{2ik}(0))+\pi^{Y_3}_{2ik}D_{2ik}(0)+\pi^{Y_3}_{3ik}D_{3ik}(0,D_{2ik}(0))\\&~~~~+\pi^{Y_3}_{23ik}D_{2ik}(0)D_{3ik}(0,D_{2ik}(0))\}.
\end{align*}
Then,
\begin{align*}
\mathrm{ITT}^{Y_3}_k &= \mathrm{E}\{Y_{3ik}(1, D_{2ik}(1),D_{3ik}(1,D_{2ik}(1)))-Y_{3ik}(0, D_{2ik}(0),D_{3ik}(0,D_{2ik}(0)))\}\\&=\mathrm{E}[\theta^{Y_3}_{1ik}\{Y_{1ik}(1)-Y_{1ik}(0)\}+\theta^{Y_3}_{2ik}\{Y_{2ik}(1,D_{2ik}(1))-Y_{2ik}(0,D_{2ik}(0))\}+\pi^{Y_3}_{1ik}\\&\quad +\pi^{Y_3}_{2ik}\{D_{2ik}(1)-D_{2ik}(0)\}+\pi^{Y_3}_{3ik}\{D_{3ik}(1,D_{2ik}(1))-D_{3ik}(0,D_{2ik}(0))\}+\pi^{Y_3}_{12ik}D_{2ik}(1)\\&\quad +\pi^{Y_3}_{13ik}D_{3ik}(1,D_{2ik}(1))+\pi^{Y_3}_{23ik}\{D_{2ik}(1)D_{3ik}(1,D_{2ik}(1))-D_{2ik}(0)D_{3ik}(0,D_{2ik}(0))\}\\&\quad +\pi^{Y_3}_{123ik}D_{2ik}(1)D_{3ik}(1,D_{2ik}(1))]\\&=\theta^{Y_3}_{1k}\mathrm{E}\{Y_{1ik}(1)-Y_{1ik}(0)\}+\theta^{Y_3}_{2k}\mathrm{E}\{Y_{2ik}(1,D_{2ik}(1))-Y_{2ik}(0,D_{2ik}(0))\}+\pi^{Y_3}_{1k}\\&\quad +\pi^{Y_3}_{2k}\mathrm{E}\{D_{2ik}(1)-D_{2ik}(0)\}+\pi^{Y_3}_{3k}\mathrm{E}\{D_{3ik}(1,D_{2ik}(1))-D_{3ik}(0,D_{2ik}(0))\}\\&\quad+\pi^{Y_3}_{12k}\mathrm{E}\{D_{2ik}(1)\}\\&\quad +\pi^{Y_3}_{13k}\mathrm{E}\{D_{3ik}(1,D_{2ik}(1))\}+\pi^{Y_3}_{23k}\mathrm{E}\{D_{2ik}(1)D_{3ik}(1,D_{2ik}(1))-D_{2ik}(0)D_{3ik}(0,D_{2ik}(0))\}\\&\quad +\pi^{Y_3}_{123k}\mathrm{E}\{D_{2ik}(1)D_{3ik}(1,D_{2ik}(1))\}\\&=\theta^{Y_3}_{1k}\mathrm{ITT}^{Y_1}_{k}+\theta^{Y_3}_{2k}\mathrm{ITT}^{Y_2}_{k}+\pi^{Y_3}_{1k}+\pi^{Y_3}_{2k}\mathrm{ITT}^{D_2}_{k}+\pi^{Y_3}_{3k}\mathrm{ITT}^{D_3}_{k}\\&\quad +\pi^{Y_3}_{12k}\beta^{D_2}_{k}+\pi^{Y_3}_{13k}\beta^{D_3}_{k}+\pi^{Y_3}_{23k}\mathrm{ITT}^{D_2D_3}_{k}+\pi^{Y_3}_{123k}\beta^{D_2D_3}_{k}.
\end{align*}
The second to last equality holds under Assumption $2$. Under Assumption 1, $\mathrm{ITT}^{Y_3}_k$ is identified by the coefficient of $D_{1ik}$ in the OLS regression of $Y_{3ik}$ on $D_{1ik}$ within site $k$.

\section{Implementation of the LASSO in Step 2-2}
\label{app:lasso}

\noindent\emph{Penalized and unpenalized regressors.}
The site-level model~\eqref{eq:step22-full} contains three kinds of terms: the treatment main effects and the carry-over terms, which are not penalized and always remain in the model, and the treatment interactions, which are penalized and subject to selection by the LASSO:
\begin{equation}
\begin{aligned}
\widehat{\mathrm{ITT}}_k^{Y_3}
={}& \underbrace{\pi_1^{Y_3} + \pi_2^{Y_3}\,\widehat{\mathrm{ITT}}_k^{D_2} + \pi_3^{Y_3}\,\widehat{\mathrm{ITT}}_k^{D_3}}_{\text{main effects (unpenalized)}}
+ \underbrace{\theta_1^{Y_3}\,\widehat{\mathrm{ITT}}_k^{Y_1} + \theta_2^{Y_3}\,\widehat{\mathrm{ITT}}_k^{Y_2}}_{\text{carry-over (unpenalized)}} \\
&+ \underbrace{\pi_{12}^{Y_3}\,\hat\beta_k^{D_2} + \pi_{13}^{Y_3}\,\hat\beta_k^{D_3} + \pi_{23}^{Y_3}\,\widehat{\mathrm{ITT}}_k^{D_2D_3} + \pi_{123}^{Y_3}\,\hat\beta_k^{D_2D_3}}_{\text{interactions (penalized)}}
+ \epsilon_k^{Y_3}.
\end{aligned}
\label{eq:step22-partition}
\end{equation}
The take-up rates appear among the penalized regressors because each is the ITT effect of $D_1$ on a treatment product that involves the Phase~I treatment. For example, $D_1 D_2$ equals $D_2(1)$ when $D_1 = 1$ and 0 when $D_1 = 0$, so the ITT effect of $D_1$ on $D_1 D_2$ is the take-up rate $\beta_k^{D_2}$, which therefore multiplies the interaction coefficient $\pi_{12}^{Y_3}$. Likewise, $\beta_k^{D_3}$ and $\beta_k^{D_2D_3}$ are the ITT effects of $D_1$ on $D_1 D_3$ and $D_1 D_2 D_3$, and they multiply $\pi_{13}^{Y_3}$ and $\pi_{123}^{Y_3}$.

\smallskip
\noindent\emph{The LASSO criterion.}
Let $\hat{\mathbf{y}}$ be the $K \times 1$ vector whose $k$th element is $\hat{y}_k = \widehat{\mathrm{ITT}}_k^{Y_3}$. We collect the five unpenalized regressors in the $K \times 5$ matrix $\mathbf{W}$, whose $k$th row is $\mathbf{w}_k^\top = \big(1, \widehat{\mathrm{ITT}}_k^{D_2}, \widehat{\mathrm{ITT}}_k^{D_3}, \widehat{\mathrm{ITT}}_k^{Y_1}, \widehat{\mathrm{ITT}}_k^{Y_2}\big)$, with coefficient vector $\boldsymbol{\rho} = \big(\pi_{1}^{Y_3}, \pi_{2}^{Y_3}, \pi_{3}^{Y_3}, \theta_{1}^{Y_3}, \theta_{2}^{Y_3}\big)^\top$, and the four penalized regressors in the $K \times 4$ matrix $\mathbf{Q}$, whose $k$th row is $\mathbf{q}_k^\top = \big(\hat\beta_k^{D_2}, \hat\beta_k^{D_3}, \widehat{\mathrm{ITT}}_k^{D_2D_3}, \hat\beta_k^{D_2D_3}\big)$, with coefficient vector $\boldsymbol{\gamma} = \big(\pi_{12}^{Y_3}, \pi_{13}^{Y_3}, \pi_{23}^{Y_3}, \pi_{123}^{Y_3}\big)^\top$. Because the $\ell_1$ penalty depends on the scale of the regressors, we weight each penalized coefficient by the standard deviation of its regressor,
\begin{equation}
s_j = \Big\{ K^{-1} \textstyle\sum_{k=1}^{K} (q_{kj} - \bar{q}_j)^2 \Big\}^{1/2},
\qquad j = 1, \ldots, 4,
\label{eq:lasso-standardize}
\end{equation}
where $q_{kj}$ is the $j$th element of $\mathbf{q}_k$ and $\bar{q}_j$ is its mean across schools. The LASSO estimates of $\boldsymbol{\rho}$ and $\boldsymbol{\gamma}$ jointly minimize
\begin{equation}
\frac{1}{2K}\,\big\lVert \hat{\mathbf{y}} - \mathbf{W}\boldsymbol{\rho} - \mathbf{Q}\boldsymbol{\gamma} \big\rVert_2^2 + \lambda \sum_{j=1}^{4} s_j \lvert \gamma_j \rvert,
\label{eq:lasso-matrix}
\end{equation}
in which only $\boldsymbol{\gamma}$ is penalized. This is criterion~\eqref{eq:lasso-raw} with the penalized regressors standardized; equivalently, it is the LASSO applied to the regressors $q_{kj}/s_j$, with the resulting coefficients divided by $s_j$ to return them to the original scale.

\smallskip
\noindent\emph{Equivalence to a LASSO on partialled-out data.}
Because the penalty does not involve $\boldsymbol{\rho}$, for any fixed $\boldsymbol{\gamma}$ the minimizing $\boldsymbol{\rho}$ is the OLS solution
\begin{equation}
\hat{\boldsymbol{\rho}}(\boldsymbol{\gamma}) = (\mathbf{W}^\top\mathbf{W})^{-1}\mathbf{W}^\top(\hat{\mathbf{y}} - \mathbf{Q}\boldsymbol{\gamma}),
\label{eq:rho-given-gamma}
\end{equation}
assuming that $\mathbf{W}$ has full column rank. Let $\mathbf{M}_{W} = \mathbf{I}_K - \mathbf{W}(\mathbf{W}^\top\mathbf{W})^{-1}\mathbf{W}^\top$, and let $\ddot{\mathbf{y}} = \mathbf{M}_{W}\hat{\mathbf{y}}$ and $\ddot{\mathbf{Q}} = \mathbf{M}_{W}\mathbf{Q}$ denote the response and the penalized regressors after partialling out $\mathbf{W}$. Substituting~\eqref{eq:rho-given-gamma} into~\eqref{eq:lasso-matrix} gives $\hat{\mathbf{y}} - \mathbf{W}\hat{\boldsymbol{\rho}}(\boldsymbol{\gamma}) - \mathbf{Q}\boldsymbol{\gamma} = \ddot{\mathbf{y}} - \ddot{\mathbf{Q}}\boldsymbol{\gamma}$, so the LASSO estimate of $\boldsymbol{\gamma}$ also solves
\begin{equation}
\hat{\boldsymbol{\gamma}}(\lambda) = \arg\min_{\boldsymbol{\gamma}} \left\{ \frac{1}{2K}\big\lVert \ddot{\mathbf{y}} - \ddot{\mathbf{Q}}\boldsymbol{\gamma} \big\rVert_2^2 + \lambda \sum_{j=1}^{4} s_j \lvert \gamma_j \rvert \right\},
\label{eq:lasso-partialled}
\end{equation}
and $\hat{\boldsymbol{\rho}} = \hat{\boldsymbol{\rho}}\{\hat{\boldsymbol{\gamma}}(\lambda)\}$. This penalized analogue of the Frisch--Waugh--Lovell theorem shows that the LASSO selects interaction terms based on the variation in the penalized regressors that is not explained by the main-effect and carry-over regressors. We use this result to interpret the estimator; in implementation, we solve~\eqref{eq:lasso-matrix} directly, as described next.

\smallskip
\noindent\emph{Implementation.}
We solve~\eqref{eq:lasso-matrix} with the \texttt{glmnet} package in R, supplying the four non-constant columns of $\mathbf{W}$ and the four columns of $\mathbf{Q}$ as regressors. We set the penalty factor to 0 for the columns of $\mathbf{W}$ and to 1 for the columns of $\mathbf{Q}$, so that only $\boldsymbol{\gamma}$ is penalized, and fit the intercept $\pi_1^{Y_3}$ without penalty. With \texttt{standardize = TRUE}, \texttt{glmnet} applies the weights in~\eqref{eq:lasso-standardize}. Because \texttt{glmnet} rescales nonzero penalty factors internally, its values of $\lambda$ differ from those in~\eqref{eq:lasso-matrix} by a constant factor; this changes the numerical scale of $\lambda$ but not the sequence of selected models.

\smallskip
\noindent\emph{Choice of $\lambda$.}
We choose $\lambda$ from a common grid of candidate values by leave-one-school-out cross-validation. For each school $k$ and each candidate $\lambda$, we refit the entire model, including the unpenalized coefficients and the weights $s_j$, using only the remaining $K - 1$ schools. This yields coefficient estimates $\hat{\boldsymbol{\rho}}^{(-k)}(\lambda)$ and $\hat{\boldsymbol{\gamma}}^{(-k)}(\lambda)$ that do not use school $k$. 
Let
\[
\check{y}_k^{(-k)}(\lambda) = \mathbf{w}_k^\top \hat{\boldsymbol{\rho}}^{(-k)}(\lambda) + \mathbf{q}_k^\top \hat{\boldsymbol{\gamma}}^{(-k)}(\lambda)
\]
denote the resulting out-of-sample prediction of $\hat{y}_k$. The cross-validation error is
\begin{equation}
\mathrm{CV}(\lambda) = \frac{1}{K}\sum_{k=1}^{K} \big\{ \hat{y}_k - \check{y}_k^{(-k)}(\lambda) \big\}^2.
\label{eq:cv}
\end{equation}
Let $\lambda_{\min}$ minimize $\mathrm{CV}(\lambda)$ over the grid. Under the one-standard-error rule, $\lambda^\star$ is the largest $\lambda$ in the grid such that
\[
\mathrm{CV}(\lambda) \le \mathrm{CV}(\lambda_{\min}) + \widehat{\mathrm{se}}\{\mathrm{CV}(\lambda_{\min})\},
\]
where $\widehat{\mathrm{se}}\{\mathrm{CV}(\lambda_{\min})\}$ is the sample standard deviation of the $K$ squared prediction errors $\{\hat{y}_k - \check{y}_k^{(-k)}(\lambda_{\min})\}^2$, divided by $\sqrt{K}$. We implement this with \texttt{cv.glmnet}, assigning each school to its own fold (\texttt{foldid = 1:K}, \texttt{grouped = FALSE}), and take $\lambda^\star$ as \texttt{lambda.1se}. Because \texttt{cv.glmnet} refits the full model in each fold, the held-out school contributes neither to the estimates of the unpenalized coefficients nor to the weights $s_j$ used to predict it.

\smallskip
\noindent\emph{Post-selection refit.}
Let $\hat{\mathcal{C}} \subseteq \{12, 13, 23, 123\}$ denote the indices of the interaction coefficients that are nonzero at $\lambda^\star$ in the fit to all $K$ schools. We refit~\eqref{eq:step22-full} by OLS, retaining all unpenalized terms and only the interaction terms indexed by $\hat{\mathcal{C}}$, and use the resulting coefficients in Step~3. If $\hat{\mathcal{C}}$ is empty, the refitted model contains no interaction terms.

\smallskip
\noindent\emph{Inference.}
In the school-level jackknife in Step~4, we repeat the entire procedure after each deletion: with school $k$ removed, we choose $\lambda$ by leave-one-school-out cross-validation among the remaining $K - 1$ schools, select the interaction terms, and refit the selected model by OLS. The jackknife variance therefore reflects the uncertainty in both the tuning of $\lambda$ and the selection of interaction terms.

\section{Simulation Data Generation}
\label{sim:dgp}

\textbf{Step 1}. We generate the Phase 1 treatment assignment $D_{1ik}$. Let $P_k^{(D_1)}$ denote the probability of $D_{1ik} = 1$ in site $k$ for $k = 1, \dots, K$. Let $P_k^{(D_1)} \sim \text{Uniform}(0.25, 0.35)$. Within site $k$, $P_k^{(D_1)}$ is constant for all individuals. We randomly assign $P_k^{(D_1)}n_k$ individuals to the Phase 1 treated group ($D_{1ik}=1$) in site $k$. This process will resemble the experimental design in the real-world application.

\textbf{Step 2}. We then generate a binary $U_{ik}$. Let $P_k^{(U)}$ denote the probability that $U_{ik}=1$ in site $k$ for $k=1, \dots, K$. Let $P_k^{(U)}\sim \text{Uniform}(0.25,0.45)$. Let $P_{ik}^{(U)}$ denote the probability that $U_{ik}=1$ for individual $i$ in site $k$, which is uniformly distributed around the site mean: $P_{ik}^{(U)}\sim \text{Uniform}(P_k^{(U)}-0.02, P_k^{(U)}+0.02)$. Finally, we generate $U_{ik}$ by taking random draws from Bernoulli distributions with parameter value $P_{ik}^{(U)}$.

\textbf{Step 3}. We also generate a binary $X_{ik}$. Let $P_k^{(X)}$ denote the probability that $X_{ik}=1$ in site $k$ for $k=1, \dots, K$. Let $P_k^{(X)}\sim \text{Uniform}(0.3,0.5)$. Let $P_{ik}^{(X)}$ denote the probability that $X_{ik}=1$ for individual $i$ in site $k$, which is uniformly distributed around the site mean: $P_{ik}^{(X)}\sim \text{Uniform}(P_k^{(X)}-0.02, P_k^{(X)}+0.02)$. Finally, we generate $X_{ik}$ by taking random draws from Bernoulli distributions with parameter value $P_{ik}^{(X)}$.

\textbf{Step 4}. We generate the Phase 1 outcome $Y_{1ik}(d_1)$ for $d_1=0,1$, each as a function of school-mean-centered $U_{ik}$ and $X_{ik}$ with different site-specific intercepts. To simplify, the slopes for $U_{ik}$ and $X_{ik}$ are constant across the sites and do not differ for $Y_{1ik}(0)$ and $Y_{1ik}(1)$.
$$
\begin{aligned}
    Y_{1ik}(0) &= 35 + t_{0k} + 10(X_{ik}-\bar X_k) + 20(U_{ik}-\bar U_k), \\
    Y_{1ik}(1) &= 40 + t_{0k} + t_{1k} + 10(X_{ik}-\bar X_k) + 20(U_{ik}-\bar U_k),
\end{aligned}
$$
where $t_{0k} \sim N(0,8^2)$ and $t_{1k} \sim N(0,6^2)$ are independent.

The observed Phase~1 outcome is $Y_{1ik} = D_{1ik}Y_{1ik}(1) + (1-D_{1ik})Y_{1ik}(0)$.

Given the parameter values in this data generation model, the true first-phase average treatment effect is 

$$
\begin{aligned}
    \delta_{1}^{\text{ATE}} = 5.
\end{aligned}
$$

\textbf{Step 5}. To generate the Phase 2 treatment assignment $D_{2ik}(d_1)$ for $d_1=0,1$, we specify a pair of logit models as follows:
$$
\begin{aligned}
    D_{2ik}(0) &= \mathbf{1}\left\{-(X_{ik}-\bar X_k) - (U_{ik}-\bar U_k) - 0.1Y_{1ik}(0) + s_{0k} - u_{ik}^{(0)} \ge 0\right\}, \\
    D_{2ik}(1) &= \mathbf{1}\left\{X_{ik}-\bar X_k + U_{ik}-\bar U_k + 0.05Y_{1ik}(1) + s_{1k} - u_{ik}^{(1)} \ge 0\right\},
\end{aligned}
$$
where $s_{0k}\sim N(0,1)$ and $s_{1k}\sim N(0,1)$ are independent and each i.i.d. across sites, $u_{ik}^{(0)}$ and $u_{ik}^{(1)}$ are independent i.i.d. Logistic(0, 1) random variables.

The observed Phase 2 treatment is $D_{2ik} = D_{1ik}D_{2ik}(1) + (1 - D_{1ik})D_{2ik}(0)$.

\textbf{Step 6}. We generate the Phase 2 outcome $Y_{2ik}(d_1,d_2)$ for $d_1=0,1$ and $d_2=0,1$, each as a function of $U_{ik}$, $X_{ik}$, and $Y_{1ik}(d_1)$. To simplify, the slopes for $U_{ik}$, $X_{ik}$, and $Y_{1ik}(d_1)$ are constant across sites. Consistent with the theoretical model, the slopes for $U_{ik}$, $X_{ik}$, and $Y_{1ik}(d_1)$ do not depend on $d_1$ or $d_2$.
$$
\begin{aligned}
    Y_{2ik}(0,0) &= 80 + g_{0k} + 20(X_{ik}-\bar X_k) + 40(U_{ik}-\bar U_k) + 0.2Y_{1ik}(0) + e_{ik}^{(Y_2)}, \\
    Y_{2ik}(0,1) &= 95 + g_{0k} + g_{d_2k} + 20(X_{ik}-\bar X_k) + 40(U_{ik}-\bar U_k) + 0.2Y_{1ik}(0) + e_{ik}^{(Y_2)}, \\
    Y_{2ik}(1,0) &= 90 + g_{0k} + g_{d_1k} + 20(X_{ik}-\bar X_k) + 40(U_{ik}-\bar U_k) + 0.2Y_{1ik}(1) + e_{ik}^{(Y_2)}, \\
    Y_{2ik}(1,1) &= 100 + g_{0k} + g_{d_1k} + g_{d_2k} + g_{d_1d_2k} + 20(X_{ik}-\bar X_k) + 40(U_{ik}-\bar U_k) + 0.2Y_{1ik}(1) + e_{ik}^{(Y_2)}.
\end{aligned}
$$
where $g_{0k}\sim N(0,3^2)$, $g_{d_1k}\sim N(0,2^2)$, $g_{d_2k}\sim N(0,2^2)$, and $g_{d_1d_2k}\sim N(0,1)$ are mutually independent. The error term $e_{ik}^{(Y_2)}\sim N(0,6^2)$ absorbs the individual-specific-increment to the intercept in each of the potential outcomes.

The observed Phase~2 outcome is $Y_{2ik} = D_{1ik}D_{2ik}Y_{2ik}(1,1) + D_{1ik}(1-D_{2ik})Y_{2ik}(1,0) + (1-D_{1ik})D_{2ik}Y_{2ik}(0,1) + (1-D_{1ik})(1-D_{2ik})Y_{2ik}(0,0)$.

Following this data generation model, the corresponding key parameters in our theoretical model
$$
\begin{aligned}
    Y_{2ik}(d_1,d_2) = & \pi^{Y_2}_{0k} + \pi^{Y_2}_{X0k}(X_{ik}-\bar X_k) + \pi^{Y_2}_{U0k}(U_{ik}-\bar U_k) + \theta^{Y_2}_{1k}Y_{1ik}(d_1) \\
    & + \pi^{Y_2}_{1k}d_1 + \pi^{Y_2}_{2k}d_2 + \pi^{Y_2}_{12k}d_1d_2 + e_{ik}^{(Y_2)}.
\end{aligned}
$$
are as follows:
$$
\begin{aligned}
    \pi^{Y_2}_{0k} &= 80 + g_{0k},\quad \pi^{Y_2}_{X0k} = 20,\quad \pi^{Y_2}_{U0k} = 40,\quad \theta^{Y_2}_{1k} = 0.2, \\
    \pi^{Y_2}_{1k} &= 10 + g_{d_1k},\quad \pi^{Y_2}_{2k} = 15 + g_{d_2k},\quad \pi^{Y_2}_{12k} = -5 + g_{d_1d_2k}.
\end{aligned}
$$

Given the parameter values in this data generation procedure, the true two-phase cumulative average treatment effect is
$$
\delta^{\mathrm{ATE}}_2 = \pi^{Y_2}_1 + \pi^{Y_2}_2 + \pi^{Y_2}_{12} + \delta^{\mathrm{ATE}}_1 \theta^{Y_2}_1 = 10 + 15 - 5 + 5\times0.2 = 21.
$$

\textbf{Step 7}. To generate the Phase 3 treatment assignment $D_{3ik}(d_1,d_2)$ for
$d_1=0,1$ and $d_2=0,1$, we specify a logit model that reflects the real data feature that
$D_{3ik}$ is usually equal to $D_{2ik}$ and that individuals with $d_2=d_1$ are
more likely to stay in their Phase 2 treatment group, while also allowing $D_{3ik}(d_1,d_2)$
to depend on $X_{ik}$, $U_{ik}$, $Y_{1ik}(d_1)$, and $Y_{2ik}(d_1,d_2)$.

We generate $D_{3ik}(d_1,d_2)$ as
$$
\begin{aligned}
D_{3ik}(d_1,d_2)=\mathbf{1}\Big\{&
-2.95 + 5.14\,d_2 + 0.75\,d_1 + 0.3(X_{ik}-\bar X_k) + 0.4(U_{ik}-\bar U_k) + q_{d_1d_2k} \\
&+ 0.015\big[Y_{1ik}(d_1)-\bar Y_{1k}(d_1)\big]
+ 0.010\big[Y_{2ik}(d_1,d_2)-\bar Y_{2k}(d_1,d_2)\big]
- \varepsilon_{ik}^{(d_1,d_2)} \ge 0
\Big\},
\end{aligned}
$$
where $q_{d_1d_2k}$ for $d_1=0,1$ and $d_2=0,1$ are mutually independent and each i.i.d. $N(0,0.5^2)$ across sites, and $\varepsilon_{ik}^{(d_1,d_2)}$ for $d_1=0,1$ and $d_2=0,1$ are mutually independent i.i.d. Logistic$(0,1)$ random variables.

The coefficients on $d_2$ and $d_1$ are chosen so that, when the other covariates are at
their site-specific means and the school random effects are zero, $\Pr\{D_{3ik}=d_2\}\approx 0.95$ when $d_2=d_1$ and
$\Pr\{D_{3ik}=d_2\}\approx 0.90$ when $d_2\neq d_1$, matching the real data.

The observed Phase 3 treatment is $D_{3ik} = D_{1ik}D_{2ik}D_{3ik}(1,1) + D_{1ik}(1-D_{2ik})D_{3ik}(1,0) + (1-D_{1ik})D_{2ik}D_{3ik}(0,1) + (1-D_{1ik})(1-D_{2ik})D_{3ik}(0,0).$

\textbf{Step 8}. We generate the Phase 3 (final) outcome $Y_{3ik}(d_1,d_2,d_3)$ for $d_1=0,1$, $d_2=0,1$, and $d_3=0,1$, each as a function of $U_{ik}$, $X_{ik}$, $Y_{1ik}(d_1)$, and $Y_{2ik}(d_1,d_2)$. To simplify, the slopes for $U_{ik}$, $X_{ik}$, $Y_{1ik}(d_1)$, and $Y_{2ik}(d_1,d_2)$ are constant across sites. Consistent with the theoretical model, the slopes for $U_{ik}$, $X_{ik}$, $Y_{1ik}(d_1)$, and $Y_{2ik}(d_1,d_2)$ do not depend on $d_1$, $d_2$, or $d_3$.
$$
\begin{aligned}
    Y_{3ik}(0,0,0) &= 80 + r_{000k} + 20(X_{ik}-\bar X_k) + 40(U_{ik}-\bar U_k) + 0.05Y_{1ik}(0) + 0.15Y_{2ik}(0,0) + e_{ik}^{(Y_3)}, \\
    Y_{3ik}(1,0,0) &= 85 + r_{100k} + 20(X_{ik}-\bar X_k) + 40(U_{ik}-\bar U_k) + 0.05Y_{1ik}(1) + 0.15Y_{2ik}(1,0) + e_{ik}^{(Y_3)}, \\
    Y_{3ik}(0,1,0) &= 85 + r_{010k} + 20(X_{ik}-\bar X_k) + 40(U_{ik}-\bar U_k) + 0.05Y_{1ik}(0) + 0.15Y_{2ik}(0,1) + e_{ik}^{(Y_3)}, \\
    Y_{3ik}(0,0,1) &= 85 + r_{001k} + 20(X_{ik}-\bar X_k) + 40(U_{ik}-\bar U_k) + 0.05Y_{1ik}(0) + 0.15Y_{2ik}(0,0) + e_{ik}^{(Y_3)}, \\
    Y_{3ik}(1,0,1) &= 80 + r_{101k} + 20(X_{ik}-\bar X_k) + 40(U_{ik}-\bar U_k) + 0.05Y_{1ik}(1) + 0.15Y_{2ik}(1,0) + e_{ik}^{(Y_3)}, \\
    Y_{3ik}(1,1,0) &= 90 + r_{110k} + 20(X_{ik}-\bar X_k) + 40(U_{ik}-\bar U_k) + 0.05Y_{1ik}(1) + 0.15Y_{2ik}(1,1) + e_{ik}^{(Y_3)}, \\
    Y_{3ik}(0,1,1) &= 95 + r_{011k} + 20(X_{ik}-\bar X_k) + 40(U_{ik}-\bar U_k) + 0.05Y_{1ik}(0) + 0.15Y_{2ik}(0,1) + e_{ik}^{(Y_3)}, \\
    Y_{3ik}(1,1,1) &= 95 + r_{111k} + 20(X_{ik}-\bar X_k) + 40(U_{ik}-\bar U_k) + 0.05Y_{1ik}(1) + 0.15Y_{2ik}(1,1) + e_{ik}^{(Y_3)}, \\
\end{aligned}
$$
where
$$
\begin{aligned}
    r_{000k} &= r_{0k}, \\
    r_{100k} &= r_{0k} + r_{d_1k}, \\
    r_{010k} &= r_{0k} + r_{d_2k}, \\
    r_{001k} &= r_{0k} + r_{d_3k}, \\
    r_{110k} &= r_{0k} + r_{d_1k} + r_{d_2k} + r_{d_1d_2k}, \\
    r_{101k} &= r_{0k} + r_{d_1k} + r_{d_3k} + r_{d_1d_3k}, \\
    r_{011k} &= r_{0k} + r_{d_2k} + r_{d_3k} + r_{d_2d_3k}, \\
    r_{111k} &= r_{0k} + r_{d_1k} + r_{d_2k} + r_{d_3k} + r_{d_1d_2k} + r_{d_1d_3k} + r_{d_2d_3k} + r_{d_1d_2d_3k}. \\
\end{aligned}
$$
and $r_{0k}\sim N(0,3^2)$, $r_{d_1k}\sim N(0,1)$, $r_{d_2k}\sim N(0,1)$, $r_{d_3k}\sim N(0,1)$, $r_{d_1d_2k}\sim N(0,0.5^2)$, $r_{d_1d_3k}\sim N(0,0.5^2)$, $r_{d_2d_3k}\sim N(0,0.5^2)$, $r_{d_1d_2d_3k}\sim N(0,0.5^2)$ are mutually independent and independent across sites, and $e_{ik}^{(Y_3)}\sim N(0,6^2)$ absorbs the individual-specific increment to the intercept in each of the potential outcomes.

Finally, the observed final outcome is
$$
\begin{aligned}
Y_{3ik} &= D_{1ik}D_{2ik}D_{3ik}Y_{3ik}(1,1,1) + (1-D_{1ik})D_{2ik}D_{3ik}Y_{3ik}(0,1,1) 
\nonumber\\&+ D_{1ik}(1-D_{2ik})D_{3ik}Y_{3ik}(1,0,1) + D_{1ik}D_{2ik}(1-D_{3ik})Y_{3ik}(1,1,0) 
\nonumber\\&+ (1-D_{1ik})(1-D_{2ik})D_{3ik}Y_{3ik}(0,0,1) + D_{1ik}(1-D_{2ik})(1-D_{3ik})Y_{3ik}(1,0,0) 
\nonumber\\&+ (1-D_{1ik})D_{2ik}(1-D_{3ik})Y_{3ik}(0,1,0) + (1-D_{1ik})(1-D_{2ik})(1-D_{3ik})Y_{3ik}(0,0,0).
\end{aligned}
$$

The corresponding key parameters in our theoretical model are as follows:
$$
\begin{aligned}
    Y_{3ik}(d_1,d_2,d_3) =& \pi^{Y_3}_{0k} + \pi^{Y_3}_{X0k}(X_{ik}-\bar X_k) + \pi^{Y_3}_{U0k}(U_{ik}-\bar U_k) + \theta^{Y_3}_{1k}Y_{1ik}(d_1) + \theta^{Y_3}_{2k}Y_{2ik}(d_1,d_2)\nonumber\\&+\pi^{Y_3}_{1k}d_1+\pi^{Y_3}_{2k}d_2+\pi^{Y_3}_{3k}d_3+\pi^{Y_3}_{12k}d_1d_2+\pi^{Y_3}_{13k}d_1d_3+\pi^{Y_3}_{23k}d_2d_3+\pi^{Y_3}_{123k}d_1d_2d_3 + e_{ik}^{(Y_3)}.
\end{aligned}
$$
$$
\begin{aligned}
    \pi^{Y_3}_{0k} &= 80 + r_{0k},\quad \pi^{Y_3}_{X0k} = 20,\quad \pi^{Y_3}_{U0k} = 40,\quad \theta^{Y_3}_{1k} = 0.05,\quad \theta^{Y_3}_{2k} = 0.15, \\
    \pi^{Y_3}_{1k} &= 5 + r_{d_1k},\quad \pi^{Y_3}_{2k} = 5 + r_{d_2k},\quad \pi^{Y_3}_{3k} = 5 + r_{d_3k},\quad \pi^{Y_3}_{12k} = r_{d_1d_2k}, \\
    \pi^{Y_3}_{13k} &= -10 + r_{d_1d_3k},\quad \pi^{Y_3}_{23k} = 5 + r_{d_2d_3k},\quad \pi^{Y_3}_{123k} = 5 + r_{d_1d_2d_3k}. \\
\end{aligned}
$$

Given the parameter values in this data generation procedure, the true three-phase cumulative average treatment effect is
$$
\begin{aligned}
    \delta^{\mathrm{ATE}}_3 &= \theta^{Y_3}_{1}\delta^{\mathrm{ATE}}_{1}+\theta^{Y_3}_{2}(\pi^{Y_2}_{1}+\pi^{Y_2}_{2}+\pi^{Y_2}_{12}+\theta^{Y_2}_{1}\delta^{\mathrm{ATE}}_{1})+\pi^{Y_3}_{1}+\pi^{Y_3}_{2}+\pi^{Y_3}_{3}+\pi^{Y_3}_{12}+\pi^{Y_3}_{13}+\pi^{Y_3}_{23}+\pi^{Y_3}_{123} \\
    &= 0.05 \times 5 + 0.15 \times 21 + 5 + 5 + 5 + 0 + (-10) + 5 + 5 \\
    &= 18.4.
\end{aligned}
$$

\section{Alternative Methods for Inference and Confidence Interval Coverage}
\label{sec:supp-inference-intervals}

Table~\ref{tbl:supp_inference_performance} compares the coverage rates of nominal $95\%$ confidence intervals constructed using 10 alternative methods for the covariate-adjusted MSMT-IV estimator of the three-phase cumulative ATE. For a method with true coverage of $95\%$, we use a reference range of $93.65\%$--$96.35\%$ when accounting for the uncertainty of 1,000 Monte Carlo replications \citep{morris2019using}.

Coverage of the improper normal approximation method falls below this range in both scenarios with $n_k=1{,}000$ and lies within it in the other three. For the bootstrap Wald intervals \citep{efron1979bootstrap,cameron2015practitioner}, coverage exceeds the upper limit in four scenarios with a standard normal critical value and in all five with a $t_{K-1}$ critical value. The percentile bootstrap interval \citep{efron1981nonparametric} has severe over-coverage in all five scenarios. Both bias-corrected and accelerated (BCa) intervals \citep{efron1987better} have coverage below the reference range in four of the five scenarios. Replacing site-jackknife acceleration with multilevel acceleration increases coverage from $90.3\%$ to $91.0\%$ when $K=25$ and $n_k=100$ and changes coverage by at most $0.2$ percentage points in the other four scenarios. Coverage of the equal-tailed bootstrap-$t$ interval \citep{efron1981nonparametric} ranges from $88.1\%$ to $92.0\%$, falling far below the lower limit in every scenario. The symmetric bootstrap-$t$ interval \citep{hall1988symmetric} achieves coverage closer to $95\%$ than its equal-tailed counterpart in every scenario. Its coverage lies within the reference range in two scenarios but above the upper limit in the other three.

For the site-level jackknife, coverage lies within the reference range in the same four scenarios whether we use a standard normal critical value or a $t_{K-1}$ critical value \citep{mackinnon2023fast}. Both site-level jackknife methods have over-coverage in the scenario with the smallest sample size ($K=25$ and $n_k=100$), while the coverage rate of the site-level jackknife $z$ interval is closer to $95\%$. Table~\ref{tbl:supp_jackknife_length} compares the average lengths of the two site-level jackknife intervals. The two intervals use the same jackknife standard error in each replication, so the ratio of their lengths equals the ratio of their critical values and depends only on $K$. The $t$ interval is $5.30\%$ longer than the $z$ interval with 25 sites, $1.66\%$ longer with 75 sites, and $1.24\%$ longer with 100 sites.

\begin{table}[!htbp]
\centering
\begin{threeparttable}
\caption{Coverage rates (\%) of nominal $95\%$ confidence intervals for the three-phase cumulative ATE}
\label{tbl:supp_inference_performance}
\small
\setlength{\tabcolsep}{5pt}
\begin{tabular}{@{}lrrrrr@{}}
\toprule
& $K=75$ & \multicolumn{2}{c}{$K=25$}
         & \multicolumn{2}{c}{$K=100$} \\
\cmidrule(lr){2-2}\cmidrule(lr){3-4}\cmidrule(lr){5-6}
Method & $50$ & $100$ & $1{,}000$ & $100$ & $1{,}000$ \\
\midrule
Improper normal approximation     & 95.4 & 94.4 & 92.7 & 94.1 & 93.1 \\
Bootstrap Wald ($z$)              & 97.9 & 97.7 & 97.1 & 97.3 & 96.2 \\
Bootstrap Wald ($t$)              & 98.0 & 98.1 & 97.9 & 97.6 & 96.5 \\
Percentile bootstrap              & 99.5 & 99.7 & 99.4 & 99.3 & 97.8 \\
BCa (site-jackknife acceleration) & 93.3 & 90.3 & 93.4 & 91.8 & 94.3 \\
BCa (multilevel acceleration)     & 93.3 & 91.0 & 93.6 & 91.9 & 94.3 \\
Equal-tailed bootstrap-$t$        & 89.8 & 88.1 & 90.4 & 89.3 & 92.0 \\
Symmetric bootstrap-$t$           & 96.4 & 97.5 & 95.2 & 96.4 & 94.8 \\
Site-level jackknife ($z$)        & 94.9 & 96.7 & 95.8 & 94.5 & 94.6 \\
Site-level jackknife ($t$)        & 95.4 & 97.7 & 96.3 & 94.8 & 94.9 \\
\bottomrule
\end{tabular}
\begin{tablenotes}[flushleft]
\footnotesize
\item \textit{Note.} $K$ is the number of sites, and the column headings give the number of individuals per site, $n_k$. In the Wald and jackknife rows, $z$ and $t$ denote standard normal and $t_{K-1}$ critical values, respectively. The improper method extends the two-phase benchmark of \citet{hong2026twophase}. Both BCa variants use the transformation of \citet{efron1987better}, implemented by the R package \texttt{boot}, while the multilevel acceleration is our adaptation for multilevel resampling.
\end{tablenotes}
\end{threeparttable}
\end{table}

\begin{table}[!htbp]
\centering
\begin{threeparttable}
\caption{Average lengths of nominal $95\%$ site-level jackknife confidence intervals for the three-phase cumulative ATE}
\label{tbl:supp_jackknife_length}
\small
\setlength{\tabcolsep}{5pt}
\begin{tabular}{@{}lrrrrr@{}}
\toprule
& $K=75$ & \multicolumn{2}{c}{$K=25$}
         & \multicolumn{2}{c}{$K=100$} \\
\cmidrule(lr){2-2}\cmidrule(lr){3-4}\cmidrule(lr){5-6}
Method & $50$ & $100$ & $1{,}000$ & $100$ & $1{,}000$ \\
\midrule
Site-level jackknife ($z$) & 6.794 & 12.753 & 9.715 & 4.938 & 3.444 \\
Site-level jackknife ($t$) & 6.907 & 13.429 & 10.230 & 4.999 & 3.487 \\
\bottomrule
\end{tabular}
\begin{tablenotes}[flushleft]
\footnotesize
\item \textit{Note.} $K$ is the number of sites, and the column headings give the number of individuals per site, $n_k$. The interval lengths are in outcome units and averaged across 1,000 Monte Carlo replications per scenario. 
\end{tablenotes}
\end{threeparttable}
\end{table}

\newpage
\section{Missing Patterns in the Application Study}

There are no missing values for gender, race, or age at kindergarten entry. The missing rates for free-lunch status, kindergarten repetition status, and special education status in kindergarten are 0.45\%, 0.48\%, and 0.03\%, respectively.

However, attrition is common, and often unavoidable, in longitudinal studies of students. Past research reported that about a third of elementary school students in the United States changed schools over a two-year span, most often because their families moved \citep{NCES2002, Rumberger2003}. In Project STAR,  attrition also occurred when students repeated a grade during the study years. Treatment data are missing for 28.6\% of students in Grade~1 and 42.1\% in Grade~2. A further 3.5\% and 3.1\% of students, respectively, have observed treatment data but missing outcome data in these grades. Nonrandom attrition can threaten external validity because the students with complete data may differ in composition from the original sample. Differential attrition across treatment groups can also threaten internal validity because the treatment groups with complete data may no longer be comparable. Because differential attrition bears directly on the identification of the cumulative ATE, we examine it further below.

Previous research has reported relatively lower attrition among students in small classes than among those in regular classes. In particular, a smaller proportion of students in small classes repeated a grade during the study years \citep{Word1990}. Because students who leave the study cohort due to grade repetition tend to be low achievers whose later scores are more often missing in regular classes than in small classes, complete-case estimates of the site-specific ITT effects on the Grade-1 and Grade-2 outcomes, and hence of the cumulative ATEs, are likely to be biased downward. 

On the other hand, as \citet{Krueger1999} reasoned, higher-income parents might have been more likely to move their children to private schools if their children were assigned to regular rather than small classes. Since these students would have scored higher on average than their classmates from lower-income families, their departure would lower the observed mean outcome in regular classes. This second form of nonrandom attrition may therefore bias the estimated site-specific ITT effects and the cumulative ATEs upward.  As the two forms of attrition may bias the outcome ITT effects in opposite directions, their net consequences for the cumulative ATE are unclear a priori. Examining this question empirically, \citet{Krueger1999} concluded that ``nonrandom attrition does not appear to bias the estimated class size effects'' (p.~516).

To assess whether differential attrition may compromise within-site randomization in our analytic sample, we examine whether the baseline covariates $X$ predict attrition differently across the $D_1=1$ and $D_1=0$ groups. To do so, we create a missing indicator $M_{ik}=1$ if individual $i$ in school $k$ left the study during kindergarten, Grade~1, or Grade~2; $M_{ik}=0$ otherwise. We conduct a two-level logistic regression analysis regressing $M$ on $D_1$, $X$, and their interactions. The model includes a school-specific random intercept and a random slope for $D_1$. We are primarily interested in the coefficients of the $D_1$-by-$X$ interactions. 

The analysis included 6,293 students from 79 schools, excluding 32 students with missing baseline covariates. The six $D_1$-by-$X$ interactions were not jointly significant (likelihood-ratio $\chi^2(6)=7.80$, $p=0.253$). Before adjusting for multiple testing, the smallest individual $p$-value was for the treatment interaction with free-lunch status (coefficient $=-0.264$, $\mathrm{SE}=0.138$, $p=0.055$); all other interaction $p$-values were at least $0.322$. The estimated random-effects covariance matrix was singular. A random-intercept-only sensitivity model yielded the same joint-test conclusion ($p=0.253$), although the free-lunch interaction had an unadjusted $p=0.043$. This interaction was not significant after Holm--Bonferroni adjustment for multiple testing (adjusted $p=0.261$). Thus, the analysis did not reject the hypothesis of common covariate--attrition associations across initial treatment groups on the log-odds scale. Note that these results do not rule out attrition bias related to unobserved determinants of the outcomes.

\end{document}